\documentclass[prx,floatfix,10pt,tightenlines,notitlepage,aps,twocolumn,showpacs,superscriptaddress,longbibliography,nofootinbib]{revtex4-2}
\usepackage{array}[=2016-10-06]
\usepackage{graphicx}

\usepackage{latexsym,amsmath,mathtools,amssymb,bbm,array,comment,quantikz}
\usepackage[normalem]{ulem}
\usepackage[dvipsnames]{xcolor}
\usepackage[colorlinks=true,allcolors=blue]{hyperref}
\usepackage{booktabs}
\usepackage{listings}
\usepackage{enumitem}
\usepackage{soul}
\usepackage{array}
\usepackage{tikz}
\usetikzlibrary{arrows.meta,calc,positioning}
\newsavebox{\origamiart}

\renewcommand{\[}{\left[}

\usepackage{titlesec}
\titleformat{\paragraph}[runin]
  {\bfseries} 
  {} 
  {0pt} 
  {} 
\titlespacing{\paragraph}{0pt}{4pt}{2pt}

\begin{document}

\title{
Real-time decoding of quantum kirigami for fast computation with a high-rate code
}

\author{Natalie C. Brown\textsuperscript{*}}
\def\thefootnote{*}\footnotetext{natalie.brown@quantinuum.com}
\author{Elijah Durso-Sabina\textsuperscript{*}}
\def\thefootnote{*}\footnotetext{elijah.durso-sabina@quantinuum.com}
\author{David T. Stephen}
\affiliation{Quantinuum, Broomfield, CO 80021, USA}
\author{Esha Swaroop}
\affiliation{\small Perimeter Institute for Theoretical Physics, Waterloo, ON N2L 2Y5, Canada}
\author{Simon Burton}
\affiliation{Quantinuum, Cambridge, UK}
\author{Cameron Foltz}
\author{Kartik Singhal}
\author{Jim Walker}
\author{Neal Erickson}
\affiliation{Quantinuum, Broomfield, CO 80021, USA}
\author{Jake Arkinstall}
\author{Bruce Evans}
\author{Kyle Hoffman}
\affiliation{Quantinuum, Broomfield, CO 80021, USA}
\author{Joan Dreiling}
\author{Michael Mills}
\author{Annie Park}
\author{Adam Reed}
\affiliation{Quantinuum, Broomfield, CO 80021, USA}
\author{Richard Morrison}
\author{Isobel Hooper}
\author{Chester Wringe}
\author{Will Angenent}
\affiliation{Quantinuum, Cambridge, UK}

\author{Justin G. Lietz}
\author{Muyuan Li}
\author{Ben Howe}
\affiliation{NVIDIA}

\author{Alex Chernoguzov}
\author{Andrew C. Potter}
\affiliation{Quantinuum, Broomfield, CO 80021, USA}

\begin{abstract}
We perform an end-to-end demonstration of universal fault-tolerant quantum computation (FTQC) utilizing a high-rate quantum low-density parity check (qLDPC) code. A low-latency link connects Quantinuum Helios, a 98-qubit trapped-ion quantum processor, to an NVIDIA GPU that runs belief propagation with ordered-statistics decoding (BP+OSD) in real time.
Data qubits are encoded in Bring’s code, a [[30,8,3]] hyperbolic surface code belonging to a family of constant-encoding-rate qLDPC codes.
We reduce time overheads of FTQC through a combination of fast automorphism and fold-transversal gates, and spacetime-correlated decoding that amortizes the cost of repeated syndrome extraction over a logical circuit.
Non-Clifford operations are implemented using resource states prepared in a [[7,1,3]] color code using a Hadamard-measurement circuit, followed by gate-teleportation via code-surgery using a universal adapter construction. We refer to this combination of code folding and cutting (surgery) as ``quantum kirigami'', and develop and benchmark a Pauli-steering method for compiling multi-qubit Clifford and non-Clifford operations into the native code operations.
\end{abstract}
\maketitle

\section{Introduction}
\label{sec:intro}
High-rate quantum low-density parity-check (qLDPC) codes are a promising approach to reduce the qubit footprint of fault-tolerant quantum error correction (QEC) by encoding many logical qubits within one block. 
Unlike codes restricted to two-dimensional local connectivity~\cite{BPT2010,dai2024localityvsquantumcodes}, high-rate qLDPC families can retain a constant encoding rate as their code distance grows~\cite{Breuckmann2016,Cohen2022}. 
This encoding efficiency makes high-rate qLDPC codes attractive for near-term experiments on logical circuits, where the physical-qubit budget is limited.

This efficient use of qubits offers a route to reducing both the space and time overheads of fault-tolerant computation. However, realizing this potential requires more than an efficient quantum memory. One must perform \textit{useful} logical operations on qubits encoded within a shared block and decode the resulting faults, whose correlations can complicate decoding. Both tasks must be accomplished without sacrificing the overhead advantages of the code. At the hardware level, nonlocal stabilizer checks and logical gates between distant qubits require flexible connectivity, which mobile-qubit architectures provide~\cite{Pino_2021,ransford2025helios98qubittrappedionquantum,Tripier2026walkingcat,Muniz2025hardware,Cain2026oratomic,Bluvstein2026architecture}.

In highly symmetric codes, this connectivity enables a family of fast fault-tolerant logical operations known as “quantum origami”~\cite{Zhu_2020,Breuckmann2024foldtransversal}. Code-preserving permutations can transform several logical qubits within a block through physical qubit transport or, where possible, software relabeling. SWAP-transversal gates combine such permutations with transversal single-qubit gates. Fold-transversal gates use a reflection symmetry to pair physical qubits and apply gates between the pairs, together with single-qubit operations.

Although this native gate set enables a variety of logical operations, it need not generate the full logical Clifford group and generally does not provide universality on its own. Generalized lattice surgery and adapters complement these symmetry-based operations by enabling selected logical Pauli measurements and resource-state teleportation~\cite{Horsman_2012,cross2025improvedqldpcsurgerylogical,Swaroop2026}. Together, these techniques combine inexpensive origami gates with individually addressable Clifford and non-Clifford operations to form a universal gate set. This combination of origami and surgery is what we call \textit{quantum kirigami}.

Realizing a universal logical gate set addresses only part of the problem. 
Real-time decoding is a central challenge for fault-tolerant quantum computation. 
The decoder must keep pace with the incoming syndrome data and return corrected measurement outcomes in time to guide the operations that depend on them.
Exploiting the fast logical gates of high-rate qLDPC codes requires the decoder to account for faults that propagate across logical operations. 
Combining these gates with correlated spacetime decoding can reduce the number of syndrome-extraction rounds per logical operation, accelerating the logical clock~\cite{Cain2024,zhou2025algorithmicfaulttolerance}. 
This reduces quantum time overhead while enlarging the classical decoding problem.

Here we demonstrate an algorithmically fault-tolerant universal gate
set~\cite{zhou2025algorithmicfaulttolerance} on Bring's code, the
$[[30,8,3]]$ hyperbolic surface code
(Fig.~\ref{fig:architecture-overview}(b)). We supplement fast origami
Clifford gates with reduced-adapter surgery~\cite{Swaroop2026} to inject
$S$ and $T$ resources from a $[[7,1,3]]$ Steane block~\cite{Steane1996}.
We couple Helios, a 98-qubit trapped-ion quantum processing unit
(QPU)~\cite{ransford2025helios98qubittrappedionquantum}, to an NVIDIA
Grace Hopper Superchip for GPU-accelerated belief propagation with
ordered statistics decoding (BP+OSD), enabling real-time correlated
decoding and adaptive control~\cite{sahay2025cnot,Cain2024}.
Additionally, we introduce \textit{Pauli-steering compilation} to synthesize target
logical operations from this gate set.

We demonstrate this small-scale fault-tolerant architecture through four benchmarking experiments detailed below. 
\begin{enumerate}
    \item \textit{Benchmarking origami gates:} Randomized mirror benchmarking of the fold-transversal and ``free" automorphism gate set.
    \item \textit{Extending the origami gate set to the kirigami gate set for universality:} Mirrored $T$-teleportation circuits and their Clifford ($S$-teleportation) proxies.
    \item \textit{Logical synthesis I:} a non-Clifford $\pi/8$ Pauli rotation of all eight logical qubits.
    \item \textit{Logical synthesis II:} an addressable logical Toffoli (CCX) gate acting on three of the eight logical qubits. 
\end{enumerate}

These experiments demonstrate the integration of logical gates,
resource-state teleportation, and real-time spacetime decoding across
multiple logical qubits in a high-rate code. Our goal is to establish
these capabilities within a single fault-tolerant architecture,
rather than to demonstrate high-fidelity logical operations or
break-even performance over unencoded physical qubits. The code
distance is also constrained by the available physical qubit budget:
accommodating the eight-logical-qubit data block together with the
auxiliary Steane block, surgery adapter, and syndrome-extraction
ancillas on the 98-qubit processor requires a compact $d=3$
implementation. This emphasis complements recent experiments on
Helios that demonstrated error suppression with increasing code
distance using fewer logical qubits~\cite{lavasani2026quantum}.

The remainder of the paper is as follows:
Section~\ref{sec:bring} presents the code, logical gates, and compilation;
Sec.~\ref{sec:decoding} describes the decoding stack. Sections~\ref{sec:timing}
and~\ref{sec:experiments} report decoder timing and the experiments, and
Sec.~\ref{sec:discussion} discusses the outlook. 
The appendices provide further details on the code, experimental methods, and circuit compilation.

\section{Bring's code and logical gates}
\label{sec:bring}

\begin{figure*}[t]
    \centering
    \begin{minipage}[t]{0.60\linewidth}
    \vspace{0pt}
    \sbox{\origamiart}{\includegraphics[width=1.47\linewidth]{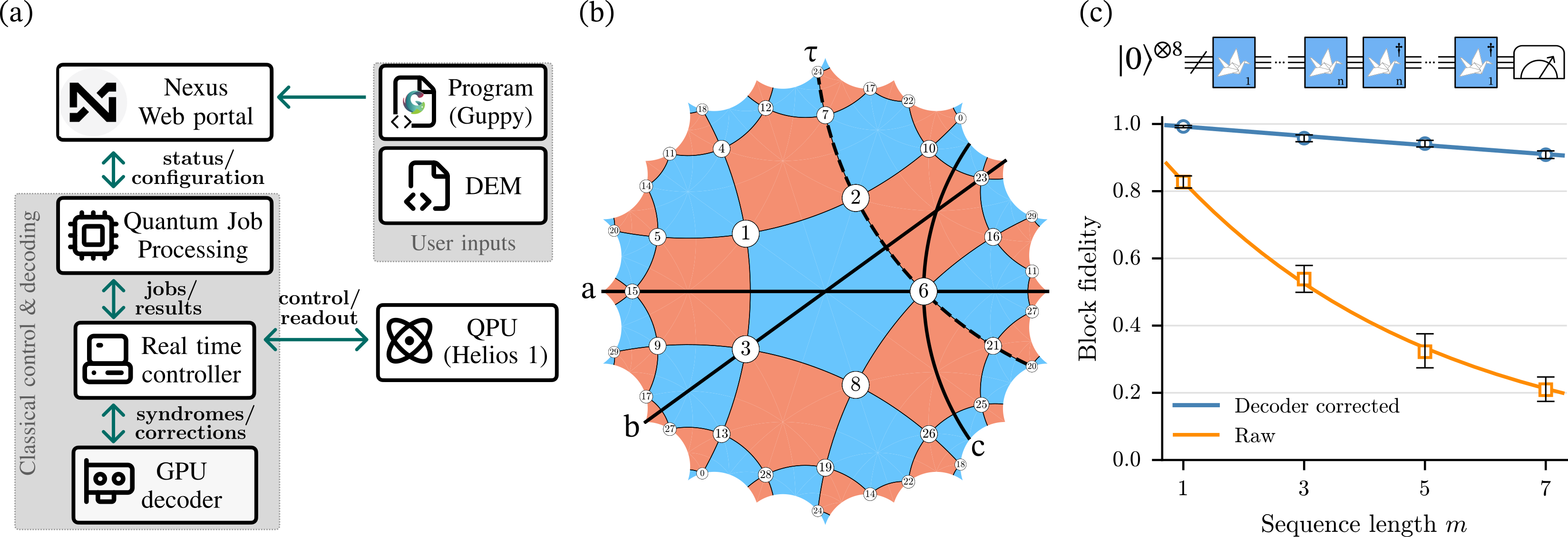}}
    \begin{tikzpicture}[x=\wd\origamiart,y=\ht\origamiart]
    \path[use as bounding box] (0,0) rectangle (.678,1);
    \begin{scope}
    \clip (0,0) rectangle (.678,1);
    \node[anchor=south west,inner sep=0,outer sep=0] at (0,0) {\usebox{\origamiart}};
    \end{scope}
    \end{tikzpicture}
    \end{minipage}\hfill%
    \begin{minipage}[t]{0.38\linewidth}
    \vspace{0pt}
    \noindent\makebox[\linewidth][l]{\small (c)}\par
    \smallskip
    \includegraphics[width=\linewidth]{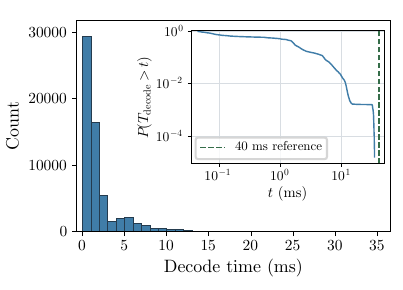}
    \end{minipage}
    \caption{\textbf{Real-time decoding on Bring's code.}
    (a) Control flow. A Guppy program and detector error model (DEM) are
    submitted through Nexus. A CPU host coordinates execution. The Helios
    controller exchanges syndrome data and corrections with the GPU decoder.
    (b) Bring's $[[30,8,3]]$ code on a genus-4 surface formed by identifying
    equally labeled boundaries of a $\{5,5\}$ tiling. Solid curves $a,b,c$
    mark the reflections implementing $\sigma_a,\sigma_b,\sigma_c$.
    The dashed fold $\tau$ is used for $\sigma_S$. Reflection across $\tau$
    with transversal $H$ gives the ZX-duality gate $\sigma_H$.
    Numbered vertices give the parallel, hook-error-free syndrome-extraction order.
    (c) Decoder processing times from $61{,}428$ invocations. The histogram
    uses $1$\,ms bins. The log--log inset shows the fraction of invocations
    with processing time greater than $t$, $P(\text{decode time}>t)$.
    The dashed line marks the $40$\,ms depth-1 circuit time used for
    comparison (Sec.~\ref{sec:timing}).}
    \label{fig:architecture-overview}
\end{figure*}

In this paper, we focus on Bring's code~\cite{Breuckmann2016,Conrad_2018,Breuckmann2024foldtransversal}, a hyperbolic surface code defined on a $\{5,5\}$ tiling of a compactification of the Poincar\'e disk into a genus-4 surface (Fig.~\ref{fig:architecture-overview}(b)). 
Bring's code encodes $k=8$ logical qubits, using $n=30$ data qubits and $m=n-k=22$ stabilizer checks, split evenly between $X$ and $Z$ type checks. The code distance is $d=3$, so this code is guaranteed to correct any single fault. 
As in the more familiar toric code, the logical operators are strings of $Z$ ($X$) encircling non-contractible cycles (dual cycles) of the genus-four surface. 
We label the eight logical qubits $\bar L_0,\dots,\bar L_7$ and choose a symplectic basis $\{(\bar X_i,\bar Z_i)\}$. Appendix~\ref{app:brings-code} gives the stabilizer generators, logical-operator supports, and signed native-gate actions in the logical basis used throughout the paper.

\subsection{Fold and automorphism gates}
\label{sec:gates}
Bring's code exhibits multiple geometric symmetries that lead to fault-tolerant logical Clifford gates.
The symmetry group of $\{5,5\}$-tiling hyperbolic surface codes is generated by three reflection symmetries about the curves $a,b,c$ indicated in Fig.~\ref{fig:architecture-overview}(b), and an additional $Z/X$ duality accompanied by a reflection $\tau$ that exchanges $X$ and $Z$ stabilizers~\cite{Breuckmann2024foldtransversal}.
The reflections $a$, $b$, and $c$ generate the 120-element automorphism group of Bring's code, each element of which acts on the logical space as a Clifford circuit of CNOTs and logical qubit permutations.
These gates are implemented by virtual qubit relabeling and corresponding updates to the syndrome and logical frames, without additional quantum gates.

The $Z/X$ duality enables a SWAP-transversal Hadamard-type gate generated by transversal Hadamard gates and swapping qubits across the $\tau$ reflection. Finally, a (fault-tolerant~\cite{burton2024genonsdoublecoversfaulttolerant}) fold-transversal logical Clifford gate, $\sigma_S$, is obtained from controlled-Z (CZ) gates between each pair of qubits exchanged in the $\tau$-reflection along with alternating physical $S$ and $S^\dagger$ on the qubits fixed by $\tau$.
We denote the three permutation gates $\sigma_a,\sigma_b,\sigma_c$ and the SWAP-transversal gate $\sigma_H$ and the fold-transversal gate $\sigma_S$. Table~\ref{tab:gateset} summarizes the native gate set, its physical implementation, and the cost charged by the compiler of Sec.~\ref{sec:compilation}.

\subsection{Gates by reduced-adapter surgery}
\label{sec:surgery}
Lattice surgery temporarily merges encoded blocks by changing the stabilizer checks that are measured~\cite{Horsman_2012,landahl2014quantum}. 
The new checks determine a joint logical parity without measuring the individual logical observables. Subsequent measurements split the blocks. Adapter constructions extend this idea to qLDPC codes by adding ancillary qubits and stabilizer checks. These adapters let us measure logical qubits jointly within a single high-rate code block or across separate blocks, even when the blocks use different codes~\cite{Swaroop2026}.
This adapter construction can be used to perform gate teleportation.
Coupling a data block to a prepared resource block and then reading out the resource block enables logical gate teleportation, with measurement-dependent corrections.
By choosing which logical observable participates in the joint measurement, we can teleport a gate onto a selected logical qubit within a shared qLDPC block.

\begin{figure}[t]
\centering
\begin{tikzpicture}[every node/.style={font=\fontsize{9}{11}\selectfont}]
\node[anchor=south west,inner sep=0] (art) at (0,0)
  {\includegraphics[width=\columnwidth]{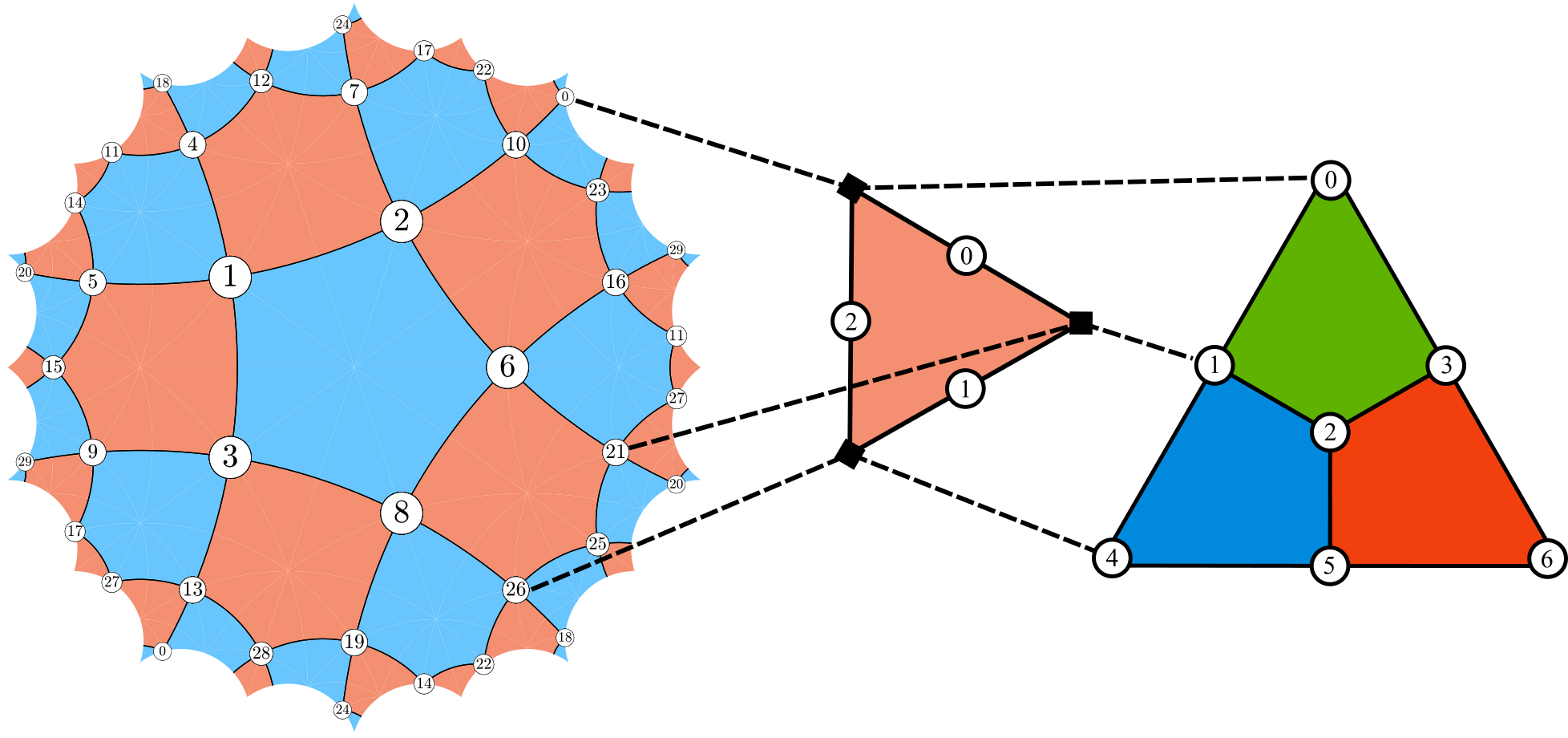}};
\begin{scope}[x={(art.south east)},y={(art.north west)}]
\node[anchor=south] at (.225,1.025) {Bring's ($B_j$)};
\node[anchor=south] at (.565,1.025) {Adapter ($A_i=e_i$)};
\node[anchor=south] at (.850,1.025) {Steane ($S_j$)};
\node at (.55726,.80109) {$V_0$};
\node at (.71063,.60870) {$V_1$};
\node at (.54294,.32065) {$V_2$};
\node[font=\fontsize{8}{9}\selectfont] at (.410,.905) {$B_0$};
\node[font=\fontsize{8}{9}\selectfont] at (.476,.485) {$B_{21}$};
\node[font=\fontsize{8}{9}\selectfont] at (.445,.250) {$B_{26}$};
\end{scope}
\end{tikzpicture}
\par\vspace{1pt}
\begin{tikzpicture}[x=\columnwidth,y=1cm,every node/.style={font=\fontsize{8}{9}\selectfont}]
\path[use as bounding box] (0,-.12) rectangle (1,.12);
\draw[fill=white,line width=.5pt] (.018,0) circle[radius=1.0mm];
\node[anchor=west] at (.035,0) {qubit};
\fill (.174,-.075) rectangle (.187,.075);
\node[anchor=west] at (.196,0) {joint $Z$ check};
\draw[dashed,line width=.6pt] (.44,0)--(.478,0);
\node[anchor=west] at (.49,0) {port incidence};
\node[anchor=east] at (.998,0) {$V_0V_1V_2=\bar Z_{\rm B}\bar Z_{\rm S}$};
\end{tikzpicture}
\caption{Reduced-adapter surgery in the reference labeling. The black
squares are joint $Z$ checks $V_i$, each acting on its two incident
adapter qubits and the Bring's and Steane ports connected by dashed lines.
Adapter qubit $A_i$ lies on edge $e_i$.
We prepare the encoded Steane resource and initialize the three adapter
qubits in $\lvert+\rangle^{\otimes3}$. Each of three merge rounds measures
the nine $Z$ checks in Table~\ref{tab:reduced-merge-checks} in Appendix~\ref{app:reduced-merge-checks}. To split the blocks, we measure all adapter
and Steane qubits in $X$, then run one full 22-check Bring
syndrome-extraction round. The final-round joint-check parity gives
$a_{\mathrm{raw}}$, and the Steane readouts give $b_{\mathrm{raw}}$
[Eq.~\eqref{eq:byproducts}]. The adapter readouts supply syndrome-boundary
information to the decoder.}
\label{fig:shared-graph}
\end{figure}

In this work, we implement $S$ and $T$ gates on a selected logical qubit of Bring's code using a resource state encoded in a seven-qubit Steane block.
To couple the two blocks, we perform a joint Pauli product measurement (PPM) of $\bar Z_{\mathrm B}\bar Z_{\mathrm S}$, where $\bar Z_{\mathrm B}$ is the logical $Z$ operator of the selected Bring's qubit and $\bar Z_{\mathrm S}$ is the logical $Z$ operator of the Steane block.
In the universal-adapter construction, this measurement uses a separate auxiliary surgery graph for each logical operator and an adapter that joins the two graphs~\cite{Swaroop2026}. 
For the Bring's and Steane operators used here, the two graphs have the same triangular structure.
We therefore use a single shared triangle of three ancillary qubits (Fig.~\ref{fig:shared-graph}) in place of the two graphs and their connecting adapter. 
We call this a \emph{reduced adapter}.
We also use a \emph{reduced-syndrome} schedule that measures fewer checks to reduce circuit depth while retaining fault tolerance in our distance-three implementation.

To illustrate the construction, we take $\bar L_4$ as the target
logical qubit in Fig.~\ref{fig:shared-graph}. For this choice, the
logical operators are
$\bar Z_{\mathrm B}=\bar Z_4=Z_{B_0}Z_{B_{21}}Z_{B_{26}}$ and
$\bar Z_{\mathrm S}=Z_{S_0}Z_{S_1}Z_{S_4}$.
Adapter qubit $A_i$ occupies
edge $e_i$ of the shared triangle ($i=0,1,2$). Each black vertex in
Fig.~\ref{fig:shared-graph} defines a weight-four $Z$ check on one Bring
qubit, one Steane qubit, and the two incident adapter qubits:
\begin{equation}
 \begin{aligned}
 V_0&=Z_{B_0}Z_{A_0}Z_{A_2}Z_{S_0},\\
 V_1&=Z_{B_{21}}Z_{A_0}Z_{A_1}Z_{S_1},\\
 V_2&=Z_{B_{26}}Z_{A_1}Z_{A_2}Z_{S_4}.
 \end{aligned}
 \label{eq:reduced-vertex-checks}
\end{equation}
In their product, each adapter Pauli appears twice and cancels, leaving
\begin{equation}
 V_0V_1V_2=\bar Z_{\mathrm B}\bar Z_{\mathrm S}.
 \label{eq:reduced-joint-parity}
\end{equation}
These qubit indices specify the configuration in
Fig.~\ref{fig:shared-graph}. 
Native Clifford gates can change the physical Pauli operator representing the Bring's logical.

We prepare the Steane resource for $S/S^\dagger$ teleportation using
Clifford operations, or for $T/T^\dagger$ using a flagged
Hadamard-measurement circuit shown in Fig.~3(b) of
Ref.~\cite{perlin2026faulttolerant}.
The three adapter qubits are initialized in
$\ket{+}^{\otimes3}$. 
We perform three merge rounds. In each round, we measure the joint checks
$V_0,V_1,V_2$, three Bring's checks, and three Steane checks.
Table~\ref{tab:reduced-merge-checks} in Appendix~\ref{app:reduced-merge-checks}
lists all nine $Z$-type checks. This \emph{reduced-syndrome merge} omits the merged-code $X$ checks and is specific to the distance-three
implementation studied here.
To split the blocks, we measure all seven Steane and all three adapter
qubits in the $X$ basis, then extract one full round of all the 22 Bring's stabilizers.
The initialization, merge history, split readout, and post-split round
are all supplied to the decoder.
Appendix~\ref{app:reduced-merge-checks} gives the support of each check and defines the raw logical outcomes.

Surgery enables teleported gates via a logical PPM of $\bar Z_{\mathrm B}$ $\bar Z_{\mathrm S}$, followed by a logical $X$ measurement with outcome $m_X$ on the Steane block.
The joint logical measurement outcome $m_{ZZ}$ is inferred from products of stabilizer measurements in the merged code, and $m_X$ is determined from the final destructive readout of the Steane code.
Clifford corrections, conditioned on these measurement outcomes are then applied to the Bring's code block.
$S$ gate corrections are implemented with a second adapter to apply to the correct logical qubit, while the Pauli corrections can be applied at the end of the circuit.
A mid-circuit decoder is required to fault-tolerantly infer the values of these logical measurements from the noisy physical ones, and decide whether a correction operation is needed.
It is crucial to perform this mid-circuit decoding with low-enough latency to avoid delaying the remainder of the logical circuit.
Appendix~\ref{app:reduced-merge-checks} defines the raw outcomes $a_{\rm raw}$ and $b_{\rm raw}$, the undecoded values of $m_{ZZ}$ and $m_X$. Sec.~\ref{sec:decoding} describes the decoder that infers them.

\subsection{Kirigami compilation}
\label{sec:compilation}
Combining the SWAP- and fold- transversal origami gates with surgery and magic states provides a quantum kirigami gate set that is universal, but looks very different than ordinary one- and two- qubit gate sets typically used for compilation. 
We now describe a general-purpose \emph{Pauli steering}
scheme to compile general eight-qubit circuits into this kirigami gate set.

Our strategy is to decompose a general Clifford+$T$ circuit into a sequence of multi-qubit Pauli rotations~\cite{Litinski_2019,Amy2019,aasen2025topologicallyfaulttolerantquantumcomputer}; the full prescription is explained in Appendix~\ref{app:steering}.
To implement one such multi-qubit Pauli rotation, $e^{i\theta P}$, we begin with a surgery-based teleportation to implement a targeted single-logical qubit Pauli rotation: $e^{i\theta Z_i}$, and then identify a Clifford circuit $C$ of origami and $S$-type gates that steers $Z_i$ by conjugation to the desired Pauli $Z_i\mapsto C^\dagger Z_i C = P$.
A key simplifying feature of this strategy is that we need only examine the \emph{orbit} of a fixed input Pauli operator, $Z_i$, under the native Clifford gates (composed of origami gates and targeted/teleported $S$ gates), rather than synthesize a specific Clifford unitary. 
This dramatically reduces the complexity of synthesis:
with $k\gg 1$ qubits, there are $4^{k}-1$ different elements of the orbit, compared to $\sim 2^{k^2}$ distinct $k$-qubit Cliffords.
For $k=8$, it is tractable to simply brute-force enumerate sequences of Clifford operations until the 65,535 different orbit elements are exhausted. 
We perform a breadth-first search to find each element using the minimum number of costly $S$-type gates, compared to cheap automorphisms.

Specifically, we define and minimize a Clifford steering cost
$c=n_{\sigma_S}+n_S$, where $n_{\sigma_S}$ counts fold-transversal
$\sigma_S$ gates and $n_S$ counts targeted teleported $S$ gates used for
steering. Automorphisms and $\sigma_H$ are assigned zero cost, since they require only qubit relabeling and single-qubit gates that can be absorbed into subsequent circuit layers
(Table~\ref{tab:gateset}). The input circuit fixes the $T$-count. 
When synthesizing a sequence of Pauli rotations, we simultaneously steer the entire sequence using a heuristic search for Cliffords that reduce the total cost of the whole sequence. Whenever this search fails, we use the optimized circuits from the exhaustive orbit enumeration to implement the next rotation in the sequence, and continue in this way until all rotations are synthesized. 

Appendix~\ref{app:steering} gives both procedures
and the orbit calculation establishing Clifford universality of the
steering gate set. This compilation procedure will be used to derive circuits for the rotation and Toffoli experiments
(Secs.~\ref{sec:rotation} and~\ref{sec:toffoli}).

\begin{table}[t]
\centering
\small
\setlength{\tabcolsep}{4pt}
\begin{tabular}{l>{\raggedright\arraybackslash}p{3.3cm}cc}
\toprule
Gate & Implementation & Rounds & Cost \\
\midrule
$\sigma_a,\sigma_b,\sigma_c$ & Qubit relabeling in software & 0 & 0 \\
$\sigma_H$ & Transversal $H$, swap across $\tau$ & 0 & 0 \\
$\sigma_S$ & CZ across $\tau$, $S/S^\dagger$ on $\tau$-fixed qubits & 1 & 1 \\
$S_i$, $T_i$ & Surgery with Steane block (Sec.~\ref{sec:surgery}) & $d+1$ & 1 \\
\bottomrule
\end{tabular}
\caption{Native gate set of Bring's code. Rounds counts syndrome-extraction rounds. Each marked fold or resource injection carries unit cost, irrespective of its round count. For fixed $T$ count, the variable Clifford steering cost is $n_{\sigma_S}+n_S$ (Sec.~\ref{sec:compilation}); the constant $T$-injection contribution is tracked separately.}
\label{tab:gateset}
\end{table}

\section{Real-time correlated decoding with algorithmic fault-tolerance}
\label{sec:decoding}
We next describe our approach to decoding over circuits built from the kirigami gate set, utilizing GPU-accelerated implementations of a BP+OSD algorithm. 
We insert a minimal number of syndrome extraction rounds required for fault-tolerance, and lean on spacetime correlated decoding to avoid the time overhead of repeated syndrome extraction between gates. For the experiments run here, the GPU-accelerated decoder performance is sufficient to enable real-time decoding over the entire circuit history, though, we remark that maintaining real-time performance for significantly larger quantum algorithms would require breaking the circuit into smaller, overlapping decoding windows to ensure scalability.

\subsection{Correlated decoding across logical gates}
For Bring's code, stabilizer measurements must be repeated multiple times to ensure robustness to measurement errors.
A straightforward schedule for a distance-$d$ code uses $d$ rounds of syndrome extraction between successive entangling gates, adding $O(d)$ time overhead per gate. Algorithmic fault tolerance~\cite{zhou2025algorithmicfaulttolerance} reduces this overhead by distributing syndrome extraction across a sequence of Clifford gates. With only $O(1)$ rounds between gates, independent of $d$, the decoder can combine syndrome measurements across $O(d)$ operations to infer faults.

The shorter schedule requires the decoder to account for how faults propagate through the intervening gates. In Bring's code, SWAP- and fold-transversal gates can propagate faults among the logical qubits of a block, so a single fault can affect measurements on several qubits in different rounds. We use BP+OSD to infer corrections from these correlations across qubits, gates, and rounds.

During gate teleportation, real-time decoding also determines which operation the circuit executes next. The decoder infers the joint logical parity from the measurements available during the shot, and the control program uses that parity to decide whether to apply a teleportation correction or not, dynamically changing the circuit executed in real-time. An incorrect decision can introduce a logical error. The decision also determines which measurements follow and how faults propagate along the executed path. We therefore compile a detector error model (DEM) from a Stim circuit model~\cite{gidney2021stim} for each circuit prefix ending at a correction decision and for each completed path.

For the non-Clifford experiments, we construct these DEMs from Clifford proxies that replace $T$ and $T^\dagger$ teleportations with $S$ and $S^\dagger$ teleportations, respectively. We retain only detector relations that hold in the non-Clifford circuit, so that intrinsically random magic-state outcomes do not produce spurious fault signals. Appendix~\ref{sec:noise} describes the DEM construction and the physical noise assumptions. Appendix~\ref{sec:decoder-config} gives the BP+OSD settings and the decoder configurations for each experiment.

\subsection{Real-time decoding and adaptive control}
\label{sec:gpu}
In our teleportation circuits, the decoded measurement outcome determines whether a correction gate is applied during the shot. The controller must therefore send the measurement results to the decoder and receive the correction bit before the circuit reaches the operation that depends on it. To support this exchange, we connect the Quantinuum Helios QPU to an NVIDIA Grace Hopper GPU through a low-latency interconnect.
Figure~\ref{fig:architecture-overview}(a) shows how the components work together. We write the experiments in Guppy, a Python-embedded language for hybrid quantum-classical programs~\cite{koch2025guppypythonic}, and submit the program and its DEMs through Quantinuum’s Nexus cloud platform.
A CPU host coordinates execution. During a shot, the real-time controller sends measurement results to the GPU, which runs BP+OSD and returns correction bits to the controller.

The Guppy program communicates with the GPU decoder through a Classical Compute Environment host using two CUDA-Q QEC calls~\cite{cudaq-qec}: \texttt{enqueue\_syndromes} and \texttt{get\_corrections}.
The \texttt{enqueue\_syndromes} call submits measurement results as they become available. Once the measurements needed to evaluate the detectors in the selected DEM are available, the decoding layer forms the detector bits and starts BP+OSD. This can happen before the program calls \texttt{get\_corrections} to retrieve the correction bits. If the result is still pending, the program waits at that call until the bits are available.
Both calls use a \texttt{decoder\_id} to select the DEM to decoder over. Appendix~\ref{sec:stack} describes the software stack and gives an example in Guppy.

For each branch decision, the time between the last required measurement and the conditional operation sets the latency budget. The decoder must also process syndrome data at the rate the circuit generates them to avoid a growing backlog~\cite{Terhal_2015}. How quickly the decoder can return a correction matters for
fault-tolerant circuits that use measurement outcomes to choose what
to do next. We therefore examine decoder timing across all four
experiments before describing their circuits and results.

\section{Decoder timing}
\label{sec:timing}
Where in the circuit the program requests a correction determines how soon the decoder must return it. A final correction can be applied to the recorded outcomes after readout, while an intermediate correction can determine which operation the controller executes next. 
The four experiments span a
range of workloads.
The origami benchmark needs only a final correction, while the weight-8 rotation, the $T$--$T^\dagger$ mirror, and the Toffoli circuit require one, two, and seven live branch decisions per shot, respectively.
We use the recorded calls to compare how often each
experiment invokes the decoder and how processing time varies with the
circuit history it receives.

At each branch point, the response time runs from when the
controller has the last measurement needed for the decision to when it
receives the correction. The response time includes sending
the last required measurement results to the decoder, forming the
detector bits, running BP+OSD, and preparing and returning the
correction to the controller.
If the circuit reaches the operation that needs the correction before
it arrives, the circuit stalls. The decoder also has to keep up with
the incoming syndrome data over the course of a run so requests do not
pile up~\cite{Terhal_2015}.

Figure~\ref{fig:architecture-overview}(c) shows processing times for
$61{,}428$ decoder invocations across $31{,}600$ completed shots.
For each invocation, we sum the logged times for
detector formation, decoding, and returing the correction. The median was
$1.17$\,ms, the 95th and 99th percentiles were $6.99$\,ms and $11.54$\,ms,
and the longest call took $34.17$\,ms
and corresponded the decision on whether to apply a correction after the fifth
$T$ injection in the Toffoli circuit. The median and 99th percentile
were about $3\%$ and $29\%$ of the $40$\,ms depth-1 circuit time marked
in the figure.

For calls made before final readout ($30{,}741$ in total), the 99th-percentile processing times were $2.06$\,ms for the weight-8 rotation, $2.20$\,ms for the $T$--$T^\dagger$ mirror, and $13.14$\,ms for Toffoli. 
The slowest $1\%$ of decoder calls across all four experiments came
from two points in the Toffoli circuit. Of those 615 calls, 101 decided
whether to apply a correction after the fifth $T$ injection, and 514
did so after the sixth.
BP did not report convergence on any of these calls.  

Longer circuit histories generally gave the decoder harder problems
to solve. In the origami mirror, increasing the sequence length from
$m=1$ to $m=7$ increased the final model from 55 to 319 detectors and
raised the 99th-percentile processing time from $1.28$ to $7.53$\,ms.
The sixth Toffoli injection accounted for 514 of the 615 slowest calls, so
we compared shots at this branch point that ran none of the five earlier $S$ corrections ($n=58$) with shots that ran all five
($n=43$). Each
correction adds syndrome measurements and operations where faults can
occur. The decoder model for shots with no earlier corrections contains
761 detectors and $20{,}388$ modeled fault mechanisms. For shots with
all five corrections, it contains $1{,}061$ detectors and $27{,}343$
modeled fault mechanisms. The median decoding time rises from
$8.68$\,ms to $13.34$\,ms.
However, Detector count alone gives an incomplete picture of decoder workload. The seventh injection had more detectors than the sixth, with only $2{,}560$--$3{,}357$ modeled fault mechanisms and a median processing time of $4.91$\,ms.

Unsurprisingly, slower decoder calls were associated with more logical failures.
Within each job, we compared the fastest and slowest quarters
of accepted shots. We made this comparison separately for each
mirror path, each weight-8 branch, and, for Toffoli, each number
of applied corrections.
In the origami mirror, the failure rate rose from 0.2\% in the fastest
timing quartile to 16.7\% in the slowest. The corresponding rates were
1.5\% and 27.7\% for the $T$--$T^\dagger$ mirror, 0.2\% and 31.0\% for
the non-Clifford weight-8 rotation, and 29.2\% and 57.6\% for Toffoli.
For weight-8, failure means failing at least one same-basis check.
Table~\ref{tab:decoder-timing-outcomes} in
Appendix~\ref{app:timing-outcomes} gives the underlying counts
and explains how we timed each shot.

The association between decoding time and logical failure appears even
in the origami benchmark, where decoding occurs after readout. This is
consistent with harder syndromes taking longer to decode and being more
likely to yield a logical failure. Across all four experiments, decoder
processing times stayed below the $40$\,ms depth-1 circuit time used for
comparison, with the longest calls concentrated at two Toffoli branch
points. How long the circuit actually waits depends on when the
correction reaches the controller relative to when the next operation
needs it.

\section{Experimental Demonstrations}
\label{sec:experiments}
We now put the ingredients together on hardware: the origami gate set of Sec.~\ref{sec:bring}, the Pauli-steering compiler and surgery-based teleportation of Sec.~\ref{sec:compilation}, and the real-time decoder of Sec.~\ref{sec:decoding}. The four experiments build on one another. Mirror benchmarking tests the origami gates alone. The $T$--$T^\dagger$ mirror adds a teleported non-Clifford gate with real-time decoder feed-forward. The weight-8 rotation uses the Pauli-steering compilation scheme to steer a single $|T\rangle$ teleportation into a high-weight Pauli rotation of the kind used in chemistry simulations, and the Toffoli experiment combines seven $|T\rangle$ teleportations into a targeted three-qubit logical gate which forms an important primitive that appears in many quantum algorithms. Each non-Clifford circuit has a corresponding Clifford proxy from which we construct the DEM. We compare proxy and non-Clifford outcome scores for the mirror and weight-8 experiments.  

For every experiment, we discard shots if we detect leakage in the data qubits at final readout or if preparation of an encoded $T$ resource state raises a flag. The fraction of shots we retain varies by experiment. Appendix~\ref{app:leakage} gives the selection criteria, how often they overlap, and the number of accepted shots.  Leakage repumping~\cite{hayes2020leakage,lavasani2026quantum} is enabled throughout, so that leaked ions are returned to the computational subspace during the circuit rather than only flagged at readout. A future implementation could replace postselection by repeating resource preparation until it succeeds and accounting for leakage in the decoder. These changes would require additional resources and affect circuit timing.

\subsection{Benchmarking origami gates}
\label{sec:rb}
As a first test of this real-time decoding framework, we benchmark the origami gate set on Bring's code using randomized mirror circuits~\cite{proctor2022mirror}.
We prepare the code in the all-zero logical state $|\bar{0}\rangle^{\otimes 8}$, apply a random sequence of origami operations followed by its exact inverse, and measure the probability of returning to the initial logical state after error correction. 

At the start of each forward layer, we sample and apply an
automorphism gate from a fixed list of 120 virtual permutations generated by
reflections $a$, $b$, and $c$ of Sec.~\ref{sec:bring}. With probability
$1/2$, we then apply a SWAP-transversal $\sigma_H$ followed by a second
automorphism gate sampled from the same list. We finish the layer with a
fold-transversal $\sigma_S$ and one full round of Bring's code syndrome
extraction. We then invert the entire sequence.
The sequence length $m$
counts the forward $\sigma_S$ gates, one per layer, and the full mirror
has $m$ forward and $m$ inverse layers.
To see how code-block survival changes with sequence length, we
sample ten random mirror circuits at each $m\in\{1,3,5,7\}$. This samples
a range of gate sequences at each length. We repeat each circuit
500 times to estimate how often it returns to the initial state, for
a total of 20,000 shots.

\begin{figure}[t]
    \centering
    \includegraphics[width=0.82\linewidth]{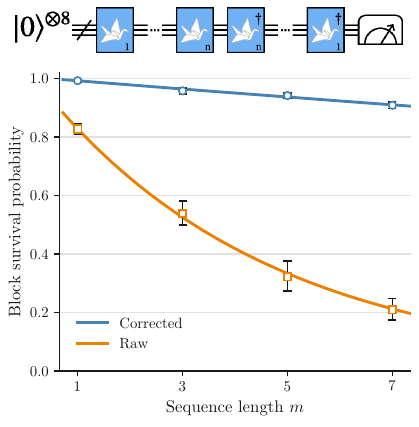}
    \caption{\textbf{Mirror benchmarking of the origami gate set.}
    Raw and decoder-corrected code-block survival probability
    [Eq.~\eqref{eq:fblock}] versus mirrored-sequence length $m$.
    Solid curves are fixed-floor exponential fits [Eq.~\eqref{eq:origami-mrb-fit}],
    with reduced $\chi^2$ of 1.3 (corrected) and 0.3 (raw).
    Error bars
show 95\% confidence intervals.}
    \label{fig:random-mirrored-sequences}
\end{figure}

The ideal output is eight logical zeros. For each circuit, a
BP+OSD decoder uses the syndrome measurements from all $2m$ layers
and the final data readout (Appendix~\ref{sec:decoder-config}). We
reconstruct the eight logical bits using Eq.~\eqref{eq:logicals}.
The code-block survival probability $F_{\mathrm{block}}$
[Eq.~\eqref{eq:fblock}] is the fraction of accepted shots in which
all eight bits are zero. Figure~\ref{fig:random-mirrored-sequences} shows
how code-block survival changes with sequence length, before (raw) and after (corrected)
decoder correction. 
We fit the decay in code-block survival with sequence length to
estimate an effective error per origami layer, including its
syndrome-extraction round.

Decoder correction substantially suppresses the decay in code-block survival
[Fig.~\ref{fig:random-mirrored-sequences}]. Corrected survival is
$99.26(17)\%$ at $m=1$ and $90.85(58)\%$ at $m=7$. Over the same range,
raw survival falls from $82.73(92)\%$ to $20.9(19)\%$.

An origami layer comprises the sampled automorphism gates, optional SWAP-transversal $\sigma_H$, $\sigma_S/\sigma_S^\dagger$ and its syndrome-extraction round.
Thus the effective error $r_{\mathrm{block}}$ (Eq.~\eqref{eq:origami-mrb-error-rate}) describes a layer rather than an isolated
$\sigma_S$ gate. Each layer contains 122 two-qubit gates: 12 CZ gates in the fold-transversal $\sigma_S/\sigma_S^{\dagger}$ operation and 110 CNOTs in the 22 stabilizer measurements.
Because a mirrored sequence contains $m$ forward $\sigma_S$ gates and $m$ inverse $\sigma_S^{\dagger}$ gates, we fit the post-selected survival curves to
\begin{equation}
    F(m)=A p^{2m}+2^{-8},
    \label{eq:origami-mrb-fit}
\end{equation}
where we assume a uniform asymptote and fix the floor to $2^{-8}$, the survival probability of a fully mixed eight-logical-qubit block. We convert the fitted decay parameter to the effective code-block error per origami layer,
\begin{equation}
    r_{\mathrm{block}}=(1-2^{-8})(1-p).
    \label{eq:origami-mrb-error-rate}
\end{equation}
The fitted rates are conditional on this fixed-floor model.

Decoder correction reduces the fitted block error per origami layer
from $10.79(48)\%$ to $0.719(45)\%$, a factor of $15.0(9)$. Fits to the
eight logical outcomes give error rates from $0.266(26)\%$ to
$0.374(29)\%$ per layer, with a mean of $0.318(20)\%$. If failures on
the eight logical qubits were independent, these rates would give a
block error of about $2.54(16)\%$. The lower fitted block error is
consistent with several logical qubits failing in the same shot.

Across the 20,000 returned shots, $2.80\%$ of detector checks
evaluated before final readout fired, compared with $1.93\%$ predicted
by the decoder's independent-fault model.
At $m=7$, we compared
accepted shots within each mirror circuit. The average detector firing
rate was higher in shots with a logical block failure ($6.08\%$) than
in shots with all eight logical outcomes correct ($3.66\%$). This is
consistent with more active syndrome records being harder for the
decoder to correct successfully.

We stream syndrome measurements to the GPU as each mirror runs
and apply the decoder's correction after final readout. 
Decoder correction reduces the fitted block
error per layer by a factor of fifteen. The next experiment uses the
same decoding framework to choose a correction during the circuit.

\subsection{Extending the origami to the kirigami: Mirrored $T$-teleportation circuits and their Clifford proxies}
\label{sec:ttdag}

The mirror benchmark of the previous experiment exercises the origami gates in a fixed Clifford circuit. Our second experiment adds non-Clifford gate teleportation and real-time decoder feed-forward. We sequentially teleport $T$ and $T^\dagger$ on $\bar{L}_4$, giving the ideal logical action $T T^\dagger = \openone$. 
The other seven logical qubits in the code block undergo a memory experiment, having not logical gate performed on them. This also demonstrates individual qubit addressability within a high-rate code.
The non-Clifford circuit uses $T/T^\dagger$ resource states; its Clifford proxy uses $S/S^\dagger$ resources with conditional $Z$ corrections also implemented via an adapter, providing an exactly simulable reference. Both prepare $\lvert\bar{+}\rangle^{\otimes 8}$ and read out all eight logical qubits in the $X$ basis, so the block-fidelity metric of Eq.~\eqref{eq:fblock} compares them directly.

At each stage $k$ ($k=1$ for $T$, $k=2$ for $T^\dagger$), the real-time decoder corrects the raw merge parity to give the branch bit $a_k$ [Eq.~\eqref{eq:branch-clean}]. If $a_k=1$, the stage has implemented the inverse of the intended gate, and we teleport a logical correction during the shot: $S$ after the first stage and $S^\dagger$ after the second. The four paths through the adaptive circuit are
\begin{equation}
\begin{aligned}
\mathrm{A}\,(0,0):&\;\, T\,T^\dagger, &
\mathrm{B}\,(0,1):&\;\, T\,T\,S^\dagger,\\
\mathrm{C}\,(1,0):&\;\, T^\dagger\,S\,T^\dagger, &
\mathrm{D}\,(1,1):&\;\, T^\dagger\,S\,T\,S^\dagger,
\end{aligned}
\label{eq:paths}
\end{equation}
with operations listed in execution order. Each path realizes the logical identity up to a tracked Pauli-$Z$ frame, to which the Steane readout parities $b_{\mathrm{raw}}^{(k)}$ contribute. We apply this frame update and the final decoder correction to the measured logical $\bar X_4$ outcome.

Even this simple branching structure requires ten DEMs per implementation: six for mid-circuit decoding and four for final decoding, one per completed path, each with its own \texttt{decoder\_id}. 
Each shot makes two decoder calls to decide whether corrections
are needed, one after the $T$ teleportation and one after the
$T^\dagger$ teleportation. Each correction the circuit applies is
followed by one additional decoder call, for a total of two to four
calls before the final readout.

We use the recorded branch decisions to see how often the circuit
runs each combination of correction gates. For the four possible paths
$(a_1,a_2)=(0,0),(0,1),(1,0),(1,1)$, the Clifford-proxy fractions were
$27.1\%$, $23.8\%$, $24.2\%$, and $24.8\%$, respectively (966 shots).
The corresponding non-Clifford fractions were $21.9\%$, $27.0\%$,
$26.6\%$, and $24.5\%$ (886 shots). In both implementations, the
fractions are close to the noiseless expectation of $25\%$ per path.
The non-Clifford circuit took a longer path more often with at least one
correction in $78.1\%$ of shots, compared with $72.9\%$ for the Clifford
proxy.

\begin{figure}
    \includegraphics[width=0.81\linewidth]{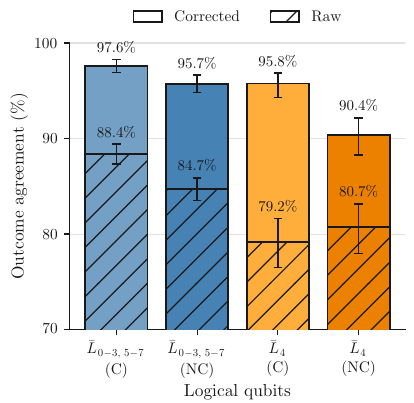}
    \caption{
    {\bf Adaptive $T$--$T^\dagger$ mirror circuit.}
    Raw and decoder-corrected logical outcome agreement for the Clifford proxy (C) and non-Clifford (NC) implementations. The target logical qubit $\bar{L}_4$ is shown separately from the seven logical qubits that act as memory, $\bar{L}_0$--$\bar{L}_3$ and $\bar{L}_5$--$\bar{L}_7$. Results are post-selected on final leakage results and, for the non-Clifford circuit, both encoded-$T$ preparation flag checks. Error bars show 95\% confidence
    intervals.
    }
    \label{fig:ttdag}
\end{figure}

Combining shots across the four paths, we compare the final logical
outcomes with the ideal ones.
Figure~\ref{fig:ttdag} shows how decoder correction improves agreement
in both circuits, separately for the target qubit $\bar{L}_4$ and for
the mean across the seven memory qubits. After correction, target
agreement is $95.8(6)\%$ for the Clifford proxy and $90.4(10)\%$ for the
non-Clifford circuit. Mean memory-qubit agreement is $97.6(3)\%$ and
$95.7(5)\%$, respectively. After decoder correction, the code-block fidelity is $92.1(9)\%$
for the Clifford proxy and $83.5(12)\%$ for the non-Clifford circuit.  

Differences in resource preparation and in how the circuits
handle corrections may contribute to the lower code-block fidelity
of the non-Clifford mirror. The proxy prepares its resources with
Clifford gates, while the non-Clifford circuit prepares $T$ and
$T^\dagger$ resources with a flagged Hadamard-measurement circuit.
Preparation faults that escape the checks can reach the data block
during teleportation. Both circuits teleport their conditional
corrections. The proxy teleports $Z$, which is its own inverse. For
an $S$ or $S^\dagger$ correction in the non-Clifford circuit, the
decoded merge parity tells us whether to track an extra $Z$ when
interpreting the final $X$-basis outcome on $\bar L_4$. Each
correction also adds gates and measurements where faults can occur.
Consistent with the longer circuits, non-Clifford code-block fidelity
falls from $90.2(21)\%$ with neither correction to $84.5(23)\%$ and
$81.8(25)\%$ on paths $(0,1)$ and $(1,0)$, respectively, and to
$78.3(28)\%$ with both. The proxy shows a weaker trend. In both
circuits, the fraction of shots with the expected $X$-basis outcome
on $\bar L_4$ shows no clear trend with the number of corrections.

As in the origami benchmark (Sec.~\ref{sec:rb}), detector firing
was higher in shots with a logical block failure. Comparing shots
that took the same path in the non-Clifford mirror, an average of
$4.81\%$ of detector checks fired in shots with a block failure,
compared with $2.68\%$ in shots with all eight logical outcomes correct.
Detector activity also varied across paths. An average of $3.26\%$ of
checks fired when both corrections ran, compared with $2.44\%$ when
neither ran.

These simple mirrored circuits demonstrate live decoder feed-forward for two
successive gate teleportations on one logical qubit. The next
experiment combines the same teleportation and correction procedure
with origami gates to implement a Pauli rotation that acts on all
eight logical qubits.

\subsection{Logical synthesis I: Weight-8 Pauli rotation}
\label{sec:rotation}

\begin{figure}[t]
    \centering
    \begin{tikzpicture}
        \node[anchor=south west, inner sep=0pt, outer sep=0pt] (wtart) at (0,0)
            {\includegraphics[width=0.48\textwidth]{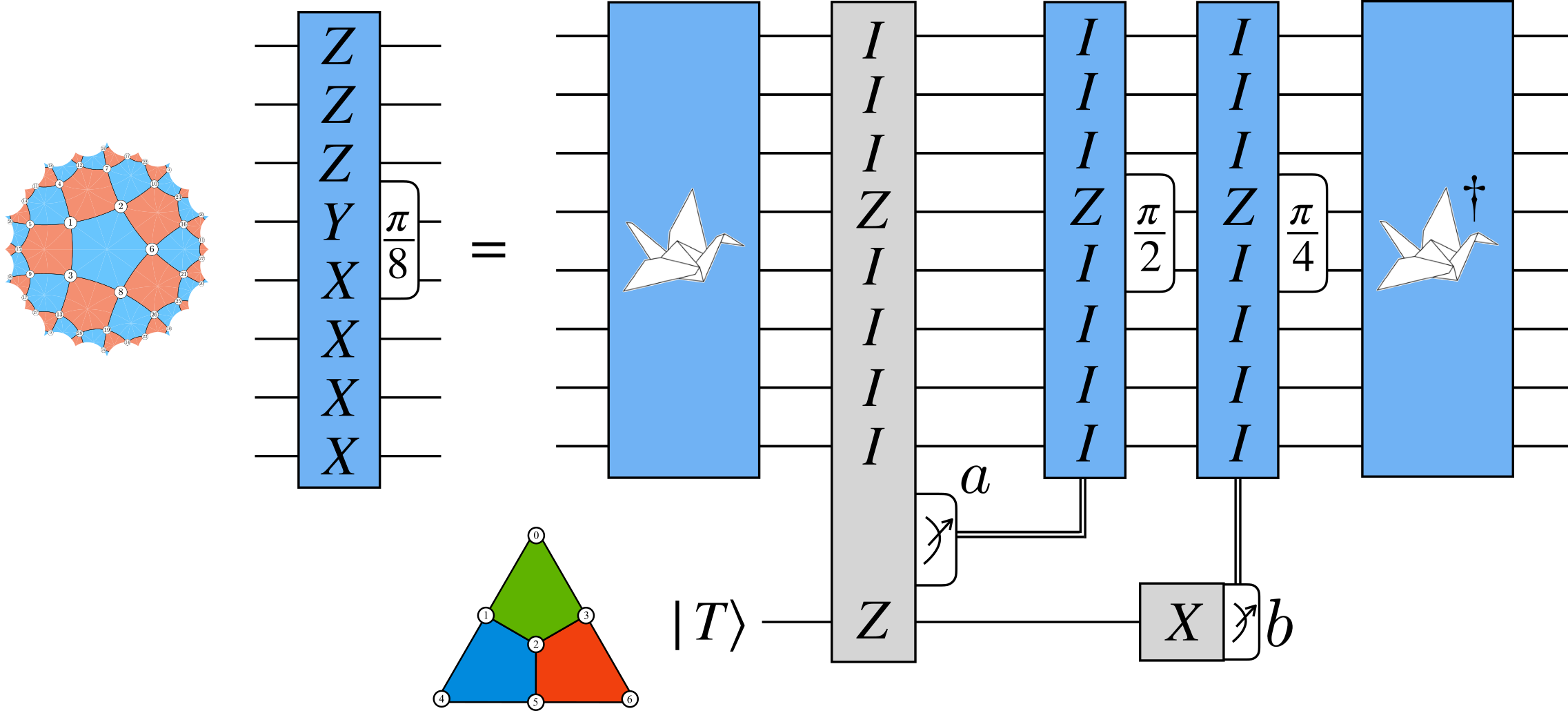}};
        \begin{scope}[x={(wtart.south east)},y={(wtart.north west)}]
            \fill[white] (0.8192,0.6146) rectangle (0.8425,0.7175);
            \node[inner sep=0pt] at (0.8306,0.6718) {\footnotesize$\pi$};
        \end{scope}
    \end{tikzpicture}
    \caption{\textbf{Circuit for the weight-8 Pauli rotation.}
    The Clifford circuit $C$ maps the signed Pauli $-\bar P$ to the
    surgery port $\bar Z_4$. We teleport $T_4$ with a conditional
    $S_4$ correction and apply $C^\dagger$ to return to the original
    logical frame.}
    \label{fig:pauli-steering}
\end{figure}

Having demonstrated teleported and targeted non-Clifford gates, we now turn to demonstrate the Pauli steering compilation strategy to implement and benchmark an arbitrary eight-qubit Pauli rotation.
In addition to forming the basis for general Pauli-steering compilation, such high-weight Pauli rotations occur directly in Hamiltonian simulation algorithms for computing electronic structure and chemical reaction rates with Jordan-Wigner fermion encodings.

As a representative example, we target the logical unitary
\begin{equation}
  U = \exp\!\left(+i\tfrac{\pi}{8}\,\bar P\right),
  \qquad
  \bar P = \bar Z_0\bar Z_1\bar Z_2\bar Y_3
           \bar X_4\bar X_5\bar X_6\bar X_7.
  \label{eq:target_rotation}
\end{equation}
The compiler of Sec.~\ref{sec:compilation} finds a native Clifford
circuit $C$ with $C^\dagger\bar Z_4 C=-\bar P$.
The circuit applies $C$, teleports $T_4$ through the reduced adapter,
and applies $C^\dagger$ (Fig.~\ref{fig:pauli-steering}). The decoded merge
parity determines whether to teleport an $S_4$ correction before
applying $C^\dagger$. The ideal corrected sequence realizes $U$ up to a
global phase [Eq.~\eqref{eq:wt8-conjugation}]. The basis changes cost two units each, for a steering
cost of four and one non-Clifford resource injection.

The branching structure is simpler than in the previous experiment,
requiring only three DEMs (one mid-circuit and two final;
Appendix~\ref{sec:decoder-config}), but the circuit itself is considerably
more complex.
Together, $C$ and $C^\dagger$ use four fold-transversal phase gates
($\sigma_S$ or $\sigma_S^\dagger$), four SWAP-transversal $\sigma_H$
gates, and 42 automorphism gates. The circuit uses eight full
Bring's syndrome-extraction rounds and three reduced merge rounds without
the correction, or nine full rounds and six reduced merge rounds with it.
These counts include the initial round and one full round after each
teleportation splits the blocks. Including resource preparation, the
non-Clifford circuit uses $1{,}035$ physical CNOTs without the correction
and $1{,}291$ with it. The full sequence is given in
Appendix~\ref{app:steering} [Eq.~\eqref{eq:wt8-gate-sequence}].

We run four settings, preparing and measuring in either the logical $Z$
or $X$ basis and labeled by preparation then readout basis ($ZZ$, $XX$,
$ZX$, $XZ$). Each setting is run for both the non-Clifford circuit and its
Clifford proxy (Sec.~\ref{sec:ttdag}).
To test the circuit across different inputs, we randomize each shot over
a fixed ensemble of 32 logical codewords. We transform the measured
outcomes back to a common logical frame before averaging. For either preparation
basis, $\bar P$ flips a fixed subset of the input bits. The ideal
non-Clifford output is therefore a superposition of two basis states:
the prepared bit string and the string obtained by applying $\bar P$.
These two components motivate complementary readout tests:
\begin{itemize}[leftmargin=*]
  \item \emph{Same basis ($ZZ$, $XX$).} Seven parity checks test whether the measured string belongs to the expected pair. The rotation creates a superposition of two bit strings, so either
is a valid measurement outcome in a same-basis setting. In $ZZ$, for
example, the two strings differ on logical qubits 3 through 7.
Both pass the same seven parity checks. We report the fraction of
accepted shots that pass all seven. In the ideal circuit, every shot
passes. Appendix~\ref{app:fidelity} gives the seven checks and their
expected signs for the non-Clifford circuit
[Eq.~\eqref{eq:wt8_population_generators}].
  \item \emph{Mixed basis ($ZX$, $XZ$).} To test whether the two output components remain coherent, we prepare the input in one basis and read out in the other. For each
shot, we compute a parity from the measured logical bits
[Eq.~\eqref{eq:wt8_mixed_paulis}]. The expected sign depends on the input,
so we multiply each measured parity by its expected sign before
averaging. In the ideal non-Clifford circuit, this average is
$1/\sqrt{2}$ in both settings. For the Clifford proxy, each input has
a definite ideal parity, so we report the fraction of shots that
match it. Appendix~\ref{app:fidelity} gives the parity and expected
sign for each setting.
\end{itemize}

Pooled over the four settings, the conditional correction ran in
$49.1\%$ of accepted Clifford-proxy shots and $50.5\%$ of accepted
non-Clifford shots, close to the ideal $50\%$ (per-setting counts in
Table~\ref{tab:wt8-branches}, Appendix~\ref{app:leakage}).

\begin{figure}[t]
    \centering
    \includegraphics[width=0.95\columnwidth]{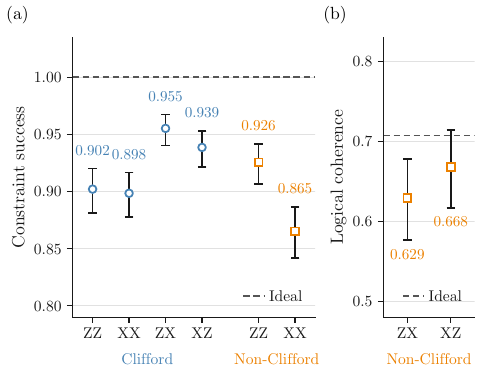}
    \caption{\textbf{Weight-8 rotation on Helios.}
    (a) Fraction of shots passing all seven same-basis constraints or
    the single mixed-basis Clifford-proxy constraint. The ideal pass
    fraction is one. (b) Non-Clifford mixed-basis parity expectations
    [Eq.~\eqref{eq:rotation_witness}], with ideal value $1/\sqrt{2}$.
    C and NC denote the Clifford proxy and non-Clifford circuit.
    Error bars
show 95\% confidence intervals.}
    \label{fig:wt8_rotation_results}
\end{figure}

Figure~\ref{fig:wt8_rotation_results}(a) shows the fraction of
shots that pass all seven checks in the same-basis settings. The
non-Clifford circuit passes in $92.6(9)\%$ of $ZZ$ shots and
$86.5(11)\%$ of $XX$ shots. The panel also shows the Clifford-proxy
results, including its single check in each mixed-basis setting.
The proxy pass fractions are $90.2(10)\%$, $89.8(10)\%$,
$95.5(7)\%$, and $93.9(8)\%$ for $ZZ$, $XX$, $ZX$, and $XZ$,
respectively. Figure~\ref{fig:wt8_rotation_results}(b) shows the
sign-aligned parity for the non-Clifford circuit. We measure
$0.629(25)$ in $ZX$ and $0.668(24)$ in $XZ$, compared with the
ideal value of $0.707$ in both settings. An incoherent mixture of
the two ideal output components would give zero in these tests.

In the non-Clifford circuit, the fraction of accepted shots passing
all seven checks was lower when the conditional $S_4$ correction ran:
$95.5(10)\%$ without and $89.5(14)\%$ with the correction for $ZZ$, and
$93.2(12)\%$ and $80.2(18)\%$ for $XX$. The Clifford proxy also had lower
pass fractions on the correction branch in all four settings. The two
non-Clifford mixed-basis parity expectations showed no resolved
difference between paths.

The mean fraction of detectors that fired was higher on the
correction branch in all four settings for both implementations. In the
non-Clifford $XX$ setting, it rose from $5.37\%$ to $6.84\%$ when the
conditional $S_4$ correction ran. In the two non-Clifford same-basis
settings, comparisons within each job and branch gave a mean firing
fraction of $5.49\%$ for accepted shots that passed all seven checks and
$10.34\%$ for those that failed at least one.

As in the mirror experiment, faults in preparing the encoded
$T$ resource can reach the data block during teleportation. The
correction branch adds a second teleportation in both circuits,
applying $S_4$ in the non-Clifford circuit and $Z_4$ in the proxy.
The lower pass fractions and higher detector activity on that
branch are consistent with the extra gates and measurements
providing more opportunities for faults. These effects can
contribute to the lower non-Clifford pass fraction in $XX$.

The weight-8 experiment shows how a single $T$ teleportation
can drive a rotation that acts on all eight logical qubits. Most
same-basis outcomes fall within the expected pair, and the
mixed-basis measurements show a clear coherence signal. The next
experiment uses the same steering method to combine seven $T$
injections into a logical Toffoli gate.

\subsection{Logical synthesis II: Toffoli gate}
\label{sec:toffoli}
We next show how to decompose other useful circuit primitives into sequences of Pauli rotations using Pauli-steering compilation. As an illustrative example, we compile and implement a logical Toffoli (CCX) gate $\overline{\mathrm{Toff}}_{012}$
with controls $\bar L_0$ and $\bar L_1$ and target $\bar L_2$. 
Toffoli gates are ubiquitous in QROM and arithmetic circuits, where they are used to implement multi-qubit controlled gates, and form an essential primitive for many quantum algorithms.

This experiment provides a practical
application of Pauli-steering compilation and real-time decoding. 
Each $T$ teleportation introduces a binary branch (Sec.~\ref{sec:ttdag}),
giving $2^7=128$ paths. Real-time feed-forward uses 254 mid-circuit DEMs. To handle the larger
final DEMs (128, one per path), we decode full histories offline
(Appendix~\ref{sec:decoder-config}).

The steering circuit uses 186 automorphisms, 20 SWAP-transversal
$\sigma_H$ gates, and 12 fold-transversal phase gates. Including preparation
and conditional corrections, each shot uses 37--44 full Bring's syndrome
rounds, 27--48 reduced merge rounds, and $5{,}447$--$7{,}239$ circuit-level
CNOTs. Appendix~\ref{sec:toffoli_deets} gives the full sequence
[Eq.~\eqref{eq:toffoli-gate-sequence}] and gate counts.

Joint synthesis of the seven rotations costs 14, compared with 24 if each
were synthesized independently with the single-axis lookup, counting both
directions of each basis change. The round counts in
Table~\ref{tab:gateset} describe the native gates; the compiled rotation and
Toffoli schedules also place full syndrome-extraction rounds after
standalone $\sigma_H$ gates (Appendices~\ref{app:steering}
and~\ref{sec:toffoli_deets}).

To construct the $Z$-basis truth table, we run eight circuits that differ
only in the prepared input. For each three-bit string $b_0b_1b_2$, we prepare
$\ket{\overline{b_0b_1b_2}}\otimes\ket{\bar{0}}^{\otimes 5}$, apply the same
Toffoli circuit, and measure all eight logical qubits in the $Z$ basis.
In the ideal truth table, the target flips when both controls are set.
We run only the Toffoli circuit on hardware and use its Clifford proxy
for DEM construction.

\begin{figure}[!tbp]
  \centering
  \includegraphics[width=\columnwidth]{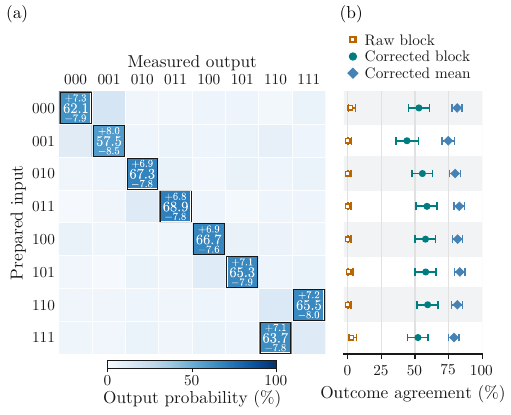}
  \caption{\textbf{Logical Toffoli truth table and raw-to-corrected
  outcome agreement.}
  \textbf{(a)} Corrected three-qubit output probabilities for
  the eight computational-basis inputs, with bit strings ordered
  as control~0, control~1, target. Spectator outcomes are
  marginalized. Outlined cells mark the ideal Toffoli output.
  \textbf{(b)} Agreement of all eight logical outcomes with
  their expected values before correction (orange squares) and
  after offline decoding (teal
  circles). Blue diamonds show the mean of the eight
  individual logical-qubit outcome agreements, including the
  five spectators. Raw outcomes retain uncorrected frame
  contributions.
  All estimates use the same accepted shots for each input,
  excluding shots with terminal data leakage or a flagged $T$ preparation. Horizontal bars denote 95\% confidence
  intervals.}
  \label{fig:logical-toffoli}
\end{figure}

Figure~\ref{fig:logical-toffoli} shows the measured truth table
and outcome agreement. Real-time mid-circuit decoding determines the branch
operations during circuit execution. After readout, we do the final
decoding offline using the full measurement record from each shot.
The decoder infers the logical corrections and the final Pauli-frame
update together. Appendix~\ref{sec:decoder-config} gives the decoder
settings.

Of the 1,600 returned shots (200 per input), 1,205 ($75.3\%$)
passed the checks in Appendix~\ref{app:leakage}. Averaging equally
over the eight inputs, the raw outcomes match the expected
eight-bit string in just $0.6(2)\%$ of shots. For the same shots,
accounting for teleportation byproducts and applying the decoder
corrections raises code-block fidelity to $54.9(14)\%$
[Eq.~\eqref{eq:fblock}]. The raw score is close to the
$2^{-8}\simeq0.39\%$ expected from uniformly random eight-bit outputs.
Using the full measurement record recovers the expected output in
more than half the shots. The expected three-qubit output is the
most frequent result for every input, including the target flips
$\ket{110}\to\ket{111}$ and $\ket{111}\to\ket{110}$. Average three-qubit truth-table agreement
is $64.6(14)\%$, and mean agreement across the eight individual
logical qubits is $80.6(7)\%$.

The block agreement requires the correct outcomes on the
three active logical qubits \textit{and} the five spectators, whereas
the truth table marginalizes spectator outcomes. Among the
542 block failures in the plotted cohort, 446 involve at least
one spectator error; 117 have correct outcomes on all three
active qubits but fail on the spectators. 
Those shots count as successes in the three-qubit truth table
and as failures in the full-block score.
These decoded error patterns do not by themselves identify the underlying physical noise mechanism.

The executed paths are shown in Fig.~\ref{fig:toffoli-branch-tree} in Appendix~\ref{app:leakage}.
Among the 1,205 accepted shots, the correction-branch fraction ranged from
$48.6\%$ to $52.4\%$ across the seven $T$ injections (ideal $50\%$), and all 128
paths occurred, with 2 to 19 accepted shots per path (9.4 on average, the
expected count for uniform branching). The branch decision most strongly associated with the
three-qubit truth-table outcome, of the seven $T$ injections, was the third.
The failure rate was $39.5(19)\%$ (249 of 631 shots) when the conditional
correction ran and $30.7(19)\%$ (176 of 574 shots) when it was skipped.
This comparison measures the association between the recorded branch and the decoded outcome. Across all
128 complete paths, eight-qubit block failure rates showed no clear
dependence on the path.

In the original detector basis of the Toffoli DEMs, the mean firing
fraction stayed close to $4.8\%$ across correction counts, although longer
paths accumulated more detection events. Among accepted shots, corrected
block agreement was $74.2\%$ in the lowest quartile by firing fraction and
$33.9\%$ in the highest. The difference in truth-table failure rates at the
third $T$ injection remained about nine percentage points after accounting
for the overall firing fraction.

The Toffoli experiment extends Pauli steering from a single
rotation to a sequence of seven $T$ rotations. Using one
teleportation port, we implement a gate on three selected logical
qubits and use live decoding to choose corrections during the
circuit. After final decoding, the expected three-qubit output is
the most frequent result for all eight inputs. Errors on the five
spectator qubits account for the gap between the truth-table and
full-block scores.

\section{Discussion and Outlook}
\label{sec:discussion}

We demonstrate all the components of a universal fault-tolerant QEC architecture using a high-rate qLDPC code on Quantinuum's Helios trapped-ion QCCD processor. We use a combination of native gates and teleportation of resource states to synthesize multi-qubit non-Clifford logical gates on Bring's code to demonstrate this architecture. All branch decisions are decoded in real time using correlated spacetime decoding except the final Toffoli decoding which is performed offline.  The decoding was done using BP+OSD on an NVIDIA GPU linked to the QPU by a low-latency interconnect. These experiments show that real-time decoding of a universal gate set on a high-rate code is possible with existing hardware.

The origami, $T$--$T^\dagger$, and weight-8 experiments use full-history decoding during execution. Toffoli uses live prefix decoding for branch decisions and full-history final decoding offline. For larger codes or higher distances, it will be necessary to simplify or restrict the decoding problem. The required number of rounds of bare syndrome extraction for fault tolerance only grows linearly with the code distance. For algorithmic fault-tolerance~\cite{zhou2025algorithmicfaulttolerance}, however, this poses a challenge since the required decoding window to remain fault-tolerant grows in space as well as time. In the worst case, the spatial growth is exponential in circuit depth. This problem could be mitigated by introducing spatial as well as temporal window decoding~\cite{sahay2025cnot} or by introducing additional rounds of syndrome extraction in regions of the circuit with high densities of entangling gates to mitigate the exponential blow-up. 

Another challenge to decoding utility-scale algorithms is decoder configuration. For gate structures whose connectivity graph contains hyper-edges, the decoding problem requires algorithmic decoders or dynamic splitting-up of the decoding problem into matchable graphs. Implementing these solutions in real-time requires tight integration of multiple stack levels. These solutions must also be verifiably fault-tolerant by construction since the problem space is too large to test each possible configuration. In particular, generating detector error models must be handled dynamically in future experiments. The size of the configuration file for pre-computed DEMs, as in Sec.~\ref{sec:toffoli}, grows exponentially with the number of conditional segments of the circuit.

While BP+OSD is fast enough for these experiments and this machine, future architectures will require algorithmic decoders which can handle larger syndrome volumes in shorter times. One promising alternative is a parallelizable version of Belief Propagation,  Relay BP~\cite{muller2025improvedbeliefpropagationsufficient}.

Higher detector firing was associated with poorer logical outcomes
in all four experiments.
Our Stim-based DEMs describe stochastic Pauli faults and omit explicit
models of leakage dynamics, coherent errors, and ion-transport noise
(Appendix~\ref{sec:noise}). The firing-rate gap leaves the contribution
of each effect unresolved. When several fault patterns explain the
same syndrome, the DEM guides which ones the decoder favors.
Calibrating transport errors, accounting for leakage, and incorporating
the effects of coherent errors into effective
DEMs~\cite{hines2026simulating} could improve those decisions.

Magic state generation presents an interesting challenge for error modeling and decoding. This experiment uses an error model for the injected magic states generated by computing the outgoing errors from the Clifford proxy circuit. Future experiments may use error models from Clifford$+ T$ simulation of resource state generation circuits. 

A possible future circuit optimization is to use auto-corrected $T$ or auto-corrected Toffoli gates~\cite{Litinski_2019}. These constructions trade an additional logical ancilla for a correction that can be tracked as a Pauli-frame update, which bypasses the need for a Clifford correction (in the form of a second S-injection). Most usefully, the auto-corrected $T$ gate allows the data qubits to proceed with further computation
without waiting for the relevant measurement outcome, thereby speeding up the logic execution.

For larger systems with automorphism and fold-transversal gates, unitary synthesis will become a challenge. These gates generally act on many logical qubits at once, rendering targeted gates challenging to produce. The lookup table approach in Appendix~\ref{app:steering} becomes prohibitively expensive as the number of logical qubits involved in each gate increases. The best solution to this is an open problem.

In the future, this architecture may be useful for exploring other logical gate modalities. Logical gates generated by homomorphic CNOTs~\cite{benhemou2026automatedlogicalcliffordgadgets}, cat-state-based logical measurements, Dehn twists~\cite{tiew2024lowoverheadentanglinggatesgeneralised,lavasani2019dehn}, fast surgery~\cite{baspin2025fastsurgeryquantumldpc}, and other strategies may be faster, more accurate, or more easily decodable.

To make use of the qubit savings of a high-rate code, we need to
perform gates on selected logical qubits and decode quickly enough to
guide the circuit. Pauli steering lets us use a single teleportation
port to act on different logical qubits within the same block.
Correlated decoding lets us use fewer syndrome rounds between gates
by combining measurements across several operations. We used the
decoded outcomes to choose corrections during the shot.

Scaling this approach will likely require high-rate codes with greater
distance, lower physical error rates, and ways to handle leakage and
failed resource preparation during the circuit. Keeping logical
operations fast will also likely require faster decoders and methods
for building detector error models and compiling gates as circuits grow.

\vspace{4pt}\noindent{\it Acknowledgements -- } 
We thank Ciarán Ryan-Anderson, Tony Ransford, Ali Lavasani, Noah Berthusen, and Jonas Anderson for insightful conversations, and the entire Helios hardware team for their flexibility and diligence. 

\appendix

\section{Bring's code and logical conventions}
\label{app:brings-code}
We specify the reference physical labeling and logical coordinates used
in the experiments. We label the data qubits $B_q$, $q=0,\ldots,29$, consistently with
the surgery layout in Fig.~\ref{fig:shared-graph}; adapter and Steane
labels belong to separate registers. All supports below refer
to this fixed labeling, before tracked Clifford-frame updates.

\subsection{Stabilizer generators}
\label{app:bring-stabilizers}
The $\{5,5\}$ cellulation has 30 edges, 12 vertices, and 12 faces.
Its vertex and face checks have weight five, with one product relation
in each CSS family. We use the eleven independent generators of each
type in Table~\ref{tab:bring-stabilizers},
\begin{equation}
 g_j^X=\prod_{q\in Q_j^X}X_{B_q},\qquad
 g_j^Z=\prod_{q\in Q_j^Z}Z_{B_q},\qquad j=0,\ldots,10.
 \label{eq:bring-generators}
\end{equation}
The reference codespace is their common $+1$ eigenspace. The checks
commute and have total rank 22, giving $k=30-22=8$ logical qubits. The code has
distance $d=3$. 
During the reduced merge of Sec.~\ref{sec:surgery},
the three retained Bring's checks are $g_6^Z,g_7^Z,g_8^Z$. Their merge-check
labels are given in Table~\ref{tab:reduced-merge-checks}.

\begin{table}[!htbp]
\centering\small
\setlength{\tabcolsep}{8pt}
\begin{tabular}{ccc}
\toprule
$j$ & $Q_j^X$ & $Q_j^Z$ \\
\midrule
$0$ & $\{20,19,5,24,14\}$ & $\{5,21,15,20,25\}$ \\
$1$ & $\{9,5,3,15,1\}$ & $\{4,14,1,11,5\}$ \\
$2$ & $\{3,28,8,13,19\}$ & $\{26,12,18,25,4\}$ \\
$3$ & $\{25,6,26,21,8\}$ & $\{28,7,19,12,24\}$ \\
$4$ & $\{2,4,7,1,12\}$ & $\{1,8,2,3,6\}$ \\
$5$ & $\{11,22,27,14,17\}$ & $\{15,29,23,9,16\}$ \\
$6$ & $\{17,24,9,7,29\}$ & $\{6,11,21,16,27\}$ \\
$7$ & $\{12,23,25,28,15\}$ & $\{19,26,14,8,22\}$ \\
$8$ & $\{21,13,20,27,0\}$ & $\{29,0,24,18,20\}$ \\
$9$ & $\{16,10,6,23,2\}$ & $\{22,2,17,10,7\}$ \\
$10$ & $\{18,16,4,29,11\}$ & $\{27,9,13,17,3\}$ \\
\bottomrule
\end{tabular}
\caption{Bring's stabilizer supports in the reference physical labeling.
Rows $0$--$10$ give the data-qubit supports $Q_j^X$ and $Q_j^Z$ of the
independent generators $g_j^X$ and $g_j^Z$ in
Eq.~\eqref{eq:bring-generators}. Entries follow the reference per-check
CNOT interaction order; the full circuit interleaves checks across five
layers. Tracked Clifford frames can exchange check families and remap
the physical labels.}
\label{tab:bring-stabilizers}
\end{table}

\subsection{Logical operators}
\label{app:bring-logicals}
We use the logical basis in Table~\ref{tab:bring-logicals} throughout the
paper, including the weight-eight rotation and the native-gate actions.
The listed supports define positive representatives,
\begin{equation}
 \bar X_i=\prod_{q\in Q_{X,i}}X_{B_q},\qquad
 \bar Z_i=\prod_{q\in Q_{Z,i}}Z_{B_q}.
 \label{eq:bring-logical-supports}
\end{equation}
Each $\bar X_i$ anticommutes only with $\bar Z_i$, and all logical
operators commute with the stabilizers. We use
$\bar Y_i=i\bar X_i\bar Z_i$. The representatives need not have
minimum physical weight.

\begin{table}[!htbp]
\centering\small
\setlength{\tabcolsep}{5pt}
\begin{tabular}{ccc}
\toprule
$i$ & $Q_{X,i}$ & $Q_{Z,i}$ \\
\midrule
$0$ & $\{1,6,11\}$ & $\{1,7,9\}$ \\
$1$ & $\{2,8,22\}$ & $\{2,12,23\}$ \\
$2$ & $\{4,5,25\}$ & $\{3,5,19\}$ \\
$3$ & $\{10,13,17\}$ & $\{10,16,18\}$ \\
$4$ & $\{0,24,28\}$ & $\{0,21,26\}$ \\
$5$ & $\{6,8,11,14,15,20,29\}$ & $\{7,9,12,14,15,20,27\}$ \\
$6$ & $\left\{\begin{gathered}1,2,4,9,11,14,20,\\22,23,24,25,27,28\end{gathered}\right\}$ & $\{1,2,11,15,18,22,23\}$ \\
$7$ & $\{1,2,9,13,14,22,23\}$ & $\left\{\begin{gathered}1,2,11,14,15,\\18,20,22,23,27\end{gathered}\right\}$ \\
\bottomrule
\end{tabular}
\caption{Physical supports of the logical Pauli representatives used
throughout the paper, in the fixed data-qubit labeling of
Eq.~\eqref{eq:bring-logical-supports}.}
\label{tab:bring-logicals}
\end{table}

\subsection{Signed native-gate actions}
\label{app:bring-native-actions}
Table~\ref{tab:bring-native-actions} gives $GPG^\dagger$ for the native
gates of Sec.~\ref{sec:gates} in the logical basis defined above.
An eight-letter string lists the logical factors on qubits $0$ through
$7$ from left to right; $I$ denotes identity. The displayed signs are
part of the Clifford action. Virtual permutations are represented here
as conjugations in the fixed reference labeling; the runtime implements
them through qubit relabeling and frame updates.

\begin{table*}[!t]
\centering\small
\setlength{\tabcolsep}{5pt}
\begin{tabular}{ccccccc}
\toprule
$P$ & $\sigma_a$ & $\sigma_b$ & $\sigma_c$ & $\sigma_H$ & $\sigma_S$ & $\sigma_S^\dagger$ \\
\midrule
$\bar X_{0}$ & $+\mathtt{XIIIIXXI}$ & $+\mathtt{IXXIIIXX}$ & $+\mathtt{XIIIIIII}$ & $+\mathtt{ZIIIIIII}$ & $-\mathtt{YIIIIIII}$ & $+\mathtt{YIIIIIII}$ \\
$\bar X_{1}$ & $+\mathtt{IIXIIXIX}$ & $+\mathtt{XIIIIXXI}$ & $+\mathtt{IIIIXXIX}$ & $+\mathtt{IZIIIIII}$ & $+\mathtt{IYIIIIII}$ & $-\mathtt{IYIIIIII}$ \\
$\bar X_{2}$ & $+\mathtt{IIXIIIII}$ & $+\mathtt{XIIXIXII}$ & $+\mathtt{IXXIIIXX}$ & $+\mathtt{IIZIIIII}$ & $+\mathtt{IIYIIIII}$ & $-\mathtt{IIYIIIII}$ \\
$\bar X_{3}$ & $+\mathtt{IIIXIIII}$ & $+\mathtt{IIXIXIXX}$ & $+\mathtt{IIIXIXXI}$ & $+\mathtt{IIIZIIII}$ & $-\mathtt{IIIYIIII}$ & $+\mathtt{IIIYIIII}$ \\
$\bar X_{4}$ & $+\mathtt{IXIIXIXX}$ & $+\mathtt{IIIXIXXI}$ & $+\mathtt{IIIIXIII}$ & $+\mathtt{IIIIZIII}$ & $+\mathtt{IIIIYIII}$ & $-\mathtt{IIIIYIII}$ \\
$\bar X_{5}$ & $+\mathtt{IXIXIIIX}$ & $+\mathtt{IXXIXIII}$ & $+\mathtt{XXIIIIIX}$ & $+\mathtt{IIIIIZII}$ & $+\mathtt{IIIIIYII}$ & $-\mathtt{IIIIIYII}$ \\
$\bar X_{6}$ & $+\mathtt{IXIXIXXX}$ & $+\mathtt{IXIIXIXX}$ & $+\mathtt{XXIIIXXX}$ & $+\mathtt{IIIIIIZZ}$ & $-\mathtt{IIIIIIYZ}$ & $+\mathtt{IIIIIIYZ}$ \\
$\bar X_{7}$ & $+\mathtt{IIXXIIIX}$ & $+\mathtt{XXIXXIIX}$ & $+\mathtt{XIIIXIIX}$ & $+\mathtt{IIIIIIZI}$ & $-\mathtt{IIIIIIZX}$ & $-\mathtt{IIIIIIZX}$ \\
$\bar Z_{0}$ & $+\mathtt{ZIIIIIII}$ & $+\mathtt{IZZIIIIZ}$ & $+\mathtt{ZIIIIZZZ}$ & $+\mathtt{XIIIIIII}$ & $+\mathtt{ZIIIIIII}$ & $+\mathtt{ZIIIIIII}$ \\
$\bar Z_{1}$ & $+\mathtt{IIIIZZZI}$ & $+\mathtt{ZIIIIZZZ}$ & $+\mathtt{IIZIIZZI}$ & $+\mathtt{IXIIIIII}$ & $+\mathtt{IZIIIIII}$ & $+\mathtt{IZIIIIII}$ \\
$\bar Z_{2}$ & $+\mathtt{IZZIIIIZ}$ & $+\mathtt{ZIIZIZII}$ & $+\mathtt{IIZIIIII}$ & $+\mathtt{IIXIIIII}$ & $+\mathtt{IIZIIIII}$ & $+\mathtt{IIZIIIII}$ \\
$\bar Z_{3}$ & $+\mathtt{IIIZIZZZ}$ & $+\mathtt{IIZIZIIZ}$ & $+\mathtt{IIIZIIII}$ & $+\mathtt{IIIXIIII}$ & $+\mathtt{IIIZIIII}$ & $+\mathtt{IIIZIIII}$ \\
$\bar Z_{4}$ & $+\mathtt{IIIIZIII}$ & $+\mathtt{IIIZIZZZ}$ & $+\mathtt{IZIIZIIZ}$ & $+\mathtt{IIIIXIII}$ & $+\mathtt{IIIIZIII}$ & $+\mathtt{IIIIZIII}$ \\
$\bar Z_{5}$ & $+\mathtt{ZZIIIIZI}$ & $+\mathtt{IZZIZIII}$ & $+\mathtt{IZIZIIZI}$ & $+\mathtt{IIIIIXII}$ & $+\mathtt{IIIIIZII}$ & $+\mathtt{IIIIIZII}$ \\
$\bar Z_{6}$ & $+\mathtt{ZIIIZIZI}$ & $+\mathtt{ZZIZZIZI}$ & $+\mathtt{IIZZIIZI}$ & $+\mathtt{IIIIIIIX}$ & $+\mathtt{IIIIIIZI}$ & $+\mathtt{IIIIIIZI}$ \\
$\bar Z_{7}$ & $+\mathtt{IZIIZZZZ}$ & $+\mathtt{ZIIZIIZZ}$ & $+\mathtt{IZZIIZZZ}$ & $+\mathtt{IIIIIIXX}$ & $+\mathtt{IIIIIIIZ}$ & $+\mathtt{IIIIIIIZ}$ \\
\bottomrule
\end{tabular}
\caption{Signed logical images $GPG^\dagger$ in the logical basis of
Table~\ref{tab:bring-logicals}. Column headings specify $G$; strings
use the ordering and Pauli convention defined in
Appendix~\ref{app:bring-native-actions}.}
\label{tab:bring-native-actions}
\end{table*}

\section{Methods}
\label{sec:methods}

\subsection{Figures of merit and acceptance}
\label{sec:metrics}

Each Clifford-frame logical outcome bit is reconstructed as
\begin{equation}
\bar{L}_i = \bigoplus_{q\in \mathcal{Q}_i}m_q \oplus c_i,
\label{eq:logicals}
\end{equation}
with $m_q\in\mathbb F_2$ the data-qubit measurements, $\mathcal Q_i$ the
support of the logical operator in the tracked frame, and $c_i\in\mathbb F_2$
the decoder's logical correction. Teleportation byproducts are included
where required. For the $T$--$T^\dagger$ mirror, the Pauli-$Z$ frame on
$\bar L_4$ is the XOR of the Steane readout parities from both stages
and any executed correction resources, together with the decoded
merge parities from any conditional $S/S^\dagger$ teleportations.

For experiments with deterministic ideal logical outcomes, the block
outcome agreement is
\begin{equation}
F_{\mathrm{block}} =
\frac{1}{N_{\mathrm{acc}}}\sum_{s=1}^{N_{\mathrm{acc}}}
\prod_{i=0}^{7}\mathbbm{1}\!\left[\bar{L}_i^{(s)}=\bar{L}_i^{\mathrm{ideal}}\right],
\label{eq:fblock}
\end{equation}
the fraction of accepted shots in which all eight logical outcomes match
the ideal string for the prepared input.
Individual logical-qubit agreement is the fraction
of accepted shots in which that qubit's outcome matches its ideal value.
These scores characterize performance for the tested inputs and readout
bases. Where circuits or inputs differ, the scores are evaluated
separately before the averaging described for each experiment.

\subsection{Reduced-adapter merge checks}
\label{app:reduced-merge-checks}

This appendix supplements the reduced-adapter surgery of Sec.~\ref{sec:surgery}. It lists every check measured during the merge, then shows how the merge and split measurements yield the two logical outcomes that drive adaptive teleportation. These outcomes are the inputs to the real-time decoding of Sec.~\ref{sec:gpu}.

\paragraph{Merge checks.}
The reduced-adapter merge retains three of the Bring's $Z$ stabilizers in Table~\ref{tab:bring-stabilizers} and three Steane $Z$ stabilizers. Each merge round measures these six stabilizers together with the three joint checks $V_0,V_1,V_2$ of Fig.~\ref{fig:shared-graph}. Table~\ref{tab:reduced-merge-checks} lists the physical support of all nine.

\begin{table}[!htbp]
\centering\small
\begin{tabular}{lll}
\toprule
Family & Check & $Z$ support \\
\midrule
Bring's& $\mathcal{S}_{Z_{0}}$ & $B_{6}B_{11}B_{21}B_{16}B_{27}$ \\
 & $\mathcal{S}_{Z_{1}}$ & $B_{19}B_{26}B_{14}B_{8}B_{22}$ \\
 & $\mathcal{S}_{Z_{2}}$ & $B_{29}B_{0}B_{24}B_{18}B_{20}$ \\[2pt]
Joint & $\mathcal{S}_{Z_{3}}$ & $B_{0}A_{0}A_{2}S_{0}$ \\
 & $\mathcal{S}_{Z_{4}}$ & $B_{21}A_{0}A_{1}S_{1}$ \\
 & $\mathcal{S}_{Z_{5}}$ & $B_{26}A_{1}A_{2}S_{4}$ \\[2pt]
Steane & $\mathcal{S}_{Z_{6}}$ & $S_{0}S_{1}S_{2}S_{3}$ \\
 & $\mathcal{S}_{Z_{7}}$ & $S_{1}S_{2}S_{4}S_{5}$ \\
 & $\mathcal{S}_{Z_{8}}$ & $S_{2}S_{3}S_{5}S_{6}$ \\
\bottomrule
\end{tabular}
\caption{The nine $Z$ checks of the reduced-adapter merge. $B_j$, $A_i$,
and $S_j$ denote single-qubit $Z$ operators on the qubits labeled in
Fig.~\ref{fig:shared-graph}. The joint checks are
$V_i=\mathcal{S}_{Z_{i+3}}$ for $i=0,1,2$.}
\label{tab:reduced-merge-checks}
\end{table}

\paragraph{Logical outcomes.}
Gate teleportation uses two logical outcomes, the joint parity $m_{ZZ}$ and the Steane logical-$X$ result $m_X$ (Sec.~\ref{sec:surgery}). Let $v_i$ be the outcome of the final merge-round check $V_i$. At the split, $x_j^{\mathrm S}$ ($j=0,\ldots,6$) are the destructive $X$-readout bits of the Steane block, and $x_i^{\mathrm A}$ ($i=0,1,2$) are those of the adapter qubits on edges $e_i$. For these Pauli measurements, $0$ denotes eigenvalue $+1$ and $1$ denotes $-1$. In the reference readout convention, the raw (undecoded) values of $m_{ZZ}$ and $m_X$ are
\begin{equation}
 \begin{aligned}
 a_{\mathrm{raw}}&=v_0\oplus v_1\oplus v_2,\\
 b_{\mathrm{raw}}&=x_1^{\mathrm S}\oplus x_3^{\mathrm S}\oplus x_5^{\mathrm S}.
 \end{aligned}
 \label{eq:byproducts}
\end{equation}

\paragraph{Adaptive correction.}
At gate-teleportation stage $k$, the real-time mid-circuit decoder (Sec.~\ref{sec:gpu}) processes the syndrome history to that point and returns a correction bit $c_v^{(k)}$. The program selects the next operation using the decoded bit
\begin{equation}
 a_k=a_{\mathrm{raw}}^{(k)}\oplus c_v^{(k)}.
 \label{eq:branch-clean}
\end{equation}
This correction must arrive during the live shot, before the conditional operation executes. For $T/T^\dagger$ teleportation, $a_k=1$ selects an $S/S^\dagger$ correction, itself teleported through the same adapter with a different prepared resource state. For $S/S^\dagger$ teleportation, the conditional correction is a Pauli $Z$.

The Steane outcome $b_{\mathrm{raw}}$ and the byproducts of any correction stage contribute to the tracked Pauli-$Z$ frame (Appendix~\ref{sec:metrics}). The final decoder corrects the measured logical outputs (Sec.~\ref{sec:gpu}).

\subsection{Weight-8 observables and scoring}
\label{app:fidelity}

The weight-8 settings (Sec.~\ref{sec:rotation}) use the same input
schedule over codewords $b=(b_0,b_1,b_2,b_3,b_4,0,0,0)$, with the first
five bits selected pseudorandomly. We pool accepted shots with equal weight, using
the observed input and branch frequencies within each setting. Shot
selection follows Appendix~\ref{app:leakage}.

\paragraph{Same-basis scores.}
A shot passes if all seven configured logical parity checks give their
expected signs. For the non-Clifford circuit the checks are
\begin{equation}
\begin{aligned}
\mathcal G_Z={}&\{\bar Z_0,\bar Z_1,\bar Z_2,
 \bar Z_3\bar Z_4,\bar Z_3\bar Z_5,
 \bar Z_3\bar Z_6,\bar Z_3\bar Z_7\},\\
\mathcal G_X={}&\{\bar X_0\bar X_1,\bar X_0\bar X_2,
 \bar X_0\bar X_3,\bar X_4,\bar X_5,\bar X_6,\bar X_7\}.
\end{aligned}
\label{eq:wt8_population_generators}
\end{equation}
These checks commute with $\bar P$, so the expected sign of each check
$G$ on input $b$ is $(-1)^{\sum_{j\in\operatorname{supp}G}b_j}$.

\paragraph{Mixed-basis scores.}
The measured logical parities are
\begin{equation}
\begin{aligned}
 \bar O_{ZX}&=\bar X_3\bar X_4\bar X_5\bar X_6\bar X_7,\\
 \bar O_{XZ}&=\bar Z_0\bar Z_1\bar Z_2\bar Z_3.
\end{aligned}
\label{eq:wt8_mixed_paulis}
\end{equation}
We reconstruct each parity from the terminal readout using the logical
supports in Appendix~\ref{app:brings-code}. We track the Pauli frame
through the Clifford basis changes and update it from the recorded
preparation, syndrome, and surgery outcomes for the branch taken. A
tracked Pauli that anticommutes with the measured observable flips its
parity sign. We also account for the known sign on the Clifford proxy's
correction branch and apply the online decoder correction. Finally, we
align the corrected parity with the ideal sign for the prepared input,
so the ideal expectation is positive for every input.

\paragraph{Reported estimates.}
Let $k$ count the accepted shots that pass all
seven checks in same-basis settings, or that have positive sign-aligned
parity in mixed-basis settings. Here $N_{\mathrm{acc}}$ is the accepted
count for that setting.
We report $k/N_{\mathrm{acc}}$ for both same-basis settings and for the
mixed-basis Clifford proxy.
For the non-Clifford circuit in each mixed-basis setting
$\beta\in\{ZX,XZ\}$, we estimate the sign-aligned expectation of $\bar O_\beta$ as
\begin{equation}
 \widehat{\langle \bar O_\beta\rangle}_{\mathrm{aligned}}=2k/N_{\mathrm{acc}}-1.
 \label{eq:rotation_witness}
\end{equation}

\subsection{Noise model and detector error models}
\label{sec:noise}

The decoders use circuit-specific Pauli detector error models (DEMs) rather than a single calibrated noise model shared across experiments. The priors they supply to BP+OSD are inference weights selected for decoding.

\paragraph{DEM construction.}
Each DEM is generated from a Stim~\cite{gidney2021stim} model of the corresponding circuit prefix or completed path (Sec.~\ref{sec:decoding}). The fault-to-detector matrix $H$ is distinct from the runtime measurement-to-detector map, which forms detector bits from the recorded measurements.

\paragraph{Limitations.}
The Pauli and proxy approximations do not fully describe coherent rotations or leakage dynamics, so logical-outcome discrepancies do not by themselves identify the responsible physical noise mechanism. We compute the reported scores from the logical outcomes of hardware shots that pass the acceptance criteria (Appendix~\ref{app:leakage}).

\subsection{BP+OSD and decoder configuration}
\label{sec:decoder-config}

This subsection supplements the decoder description of Sec.~\ref{sec:decoding}. We use the CUDA-Q QEC NVIDIA QLDPC decoder~\cite{cudaq-qec}, which runs BP and falls back to OSD when BP fails to converge. Each model supplies the parity-check matrix $H$ and one prior per column through \texttt{error\_rate\_vec}. Three settings matter most: the BP update rule (sum-product or min-sum, with a min-sum scale factor), the BP iteration cap, and the order of the combination-sweep OSD (OSD-CS) of Roffe et al.~\cite{Roffe2020}. Larger caps and orders generally improve accuracy at the cost of decoding time. Table~\ref{tab:decoder-settings} lists the values used, and all other controls keep their defaults. The offline decoder uses CUDA-Q QEC $0.6.0$.

As described in Sec.~\ref{sec:decoding}, we configure a separate model for each live circuit prefix and each completed path; Table~\ref{tab:decoder-settings} gives the number for each experiment. These are counts of configured models, not decoding calls: each shot queries only the models on its realized path.

\begin{table*}[!tp]
\centering\small
\setlength{\tabcolsep}{6pt}
\begin{tabular}{@{}llclccc@{}}
\toprule
Experiment & Decoder & Models & BP rule & Scale & BP cap & OSD-CS order \\
\midrule
Origami mirror (Sec.~\ref{sec:rb}) & final & $1$ per circuit & sum-product & -- & $100$ & $50$ \\
Weight-8 rotation (Sec.~\ref{sec:rotation}) & intermediate & $1$ & min-sum & $0.2$ & $50$ & $50$ \\
 & final & $2$ & min-sum & $0.2$ & $25$ & $50$ \\
$T\,T^\dagger$ mirror (Sec.~\ref{sec:ttdag}) & intermediate & $6$ & min-sum & $0.5$ & $100$ & $10$ \\
 & final & $4$ & min-sum & $0.5$ & $100$ & $10$ \\
Toffoli, live (Sec.~\ref{sec:toffoli}) & all & $254+128$ & min-sum & $0.5$ & $49$ & $10$ \\
\midrule
\emph{Toffoli, offline} & final & $128$ & min-sum & $0.5$ & $49$ & $300$ \\
\bottomrule
\end{tabular}
\caption{Selected BP+OSD settings and number of configured models (intermediate $+$ final where both are listed). The scale applies only to min-sum BP. The Toffoli live settings apply to all configured models; the $128$ final Toffoli models are decoded offline with the settings in the last row.}
\label{tab:decoder-settings}
\end{table*}

\subsection{Software stack and execution}
\label{sec:stack}

This subsection supplements the hardware and decoder description of Sec.~\ref{sec:gpu} and Fig.~\ref{fig:architecture-overview}(a).

\paragraph{Programming and execution.}
Each experiment is written in Guppy~\cite{koch2025guppypythonic}, a high-level language for hybrid quantum programs. Logical-gate frame tracking, decoder calls, and teleportation byproduct bookkeeping (Sec.~\ref{sec:surgery}) are expressed natively, so the required real-time logic executes during the shot. The program compiles to the Hierarchical Unified Graph Representation (HUGR)~\cite{koch2025hugrquantumclassicalintermediaterepresentation}, a graph-based intermediate representation for mixed quantum-classical programs, and is lowered to the executable form used by the control stack. For hardware runs, the compiled program is submitted through Nexus and executed on the Helios QPU, with the GPU decoder attached through the Classical Compute Environment host of Sec.~\ref{sec:gpu}. Depending on the experiment, shot records are archived for offline replay or reduced during execution by a streaming aggregator that accumulates the counters needed for the metrics of Appendix~\ref{sec:metrics}.

Numerical development tests use Selene~\cite{selene} with the simulator and error model specified for each test. These development models are distinct from the circuit-specific detector error models used to decode the hardware data.

\paragraph{GPU decoder interface.}
Listing~\ref{lst:gpu-feedback} shows the GPU calls that obtain the first decoded branch bit in the weight-8 rotation (Sec.~\ref{sec:rotation}). Inside the Guppy helper \texttt{injection}, the program enqueues the three joint-check outcomes of merge round $i$ under the decoder ID \texttt{dec\_id} (here \texttt{DEC\_INJ}), followed by the other required measurement groups in their configured order. Once the full circuit prefix has been enqueued, the program retrieves one correction bit and XORs it with the raw merge parity \texttt{inj1[8]} to give the branch bit \texttt{a1\_natural} [Eq.~\eqref{eq:branch-clean}]. For this non-Clifford rotation, the branch bit determines whether an $S$ correction is teleported.

\begin{lstlisting}[
  language=Python,
  basicstyle=\ttfamily\footnotesize,
  columns=fullflexible, keepspaces=true,
  showstringspaces=false, breaklines=true,
  frame=single, captionpos=b,
  caption={Guppy GPU-interface fragments from the weight-8 experiment, with constants set to their production values. Other measurement groups and result logging are omitted.},
  label={lst:gpu-feedback}]
# In injection: one merge-record group
decoder.enqueue_syndromes_ui64(
    dec_id, 3,
    pack_int(3, vertex_rounds[i].copy()), 0)
# Other configured measurement groups omitted.

# After the full prefix has been streamed
corrections0 = decoder.get_corrections_ui64(
    DEC_INJ, 1, 1)
corr0_bits = unpack_int(corrections0, 1)
a1_natural = inj1[8] ^ corr0_bits[0]
\end{lstlisting}

The enqueue call takes the decoder ID, bit count, packed word, and a logging tag, in that order; \texttt{pack\_int} and \texttt{unpack\_int} use least-significant-bit-first order. The correction call requests one output bit and resets the correction state after retrieval. The meaning of that bit is fixed by the decoder's branch-observable map.

\subsection{Logical failures by decoding time}
\label{app:timing-outcomes}

To check whether the link between slower decoding and more failures
could arise by chance, we kept each shot's decoding time fixed and
shuffled the success and failure labels among shots within each group.
This kept the number of failures in each group the same. For every
comparison in Table~\ref{tab:decoder-timing-outcomes}, none of the
$10{,}000$ shuffles produced a link as strong as the one in the data.
The Toffoli result also held when we compared shots from the same job
that took exactly the same circuit path. In that check, $288$ shots
contributed to the comparison.

\begin{table}[!htbp]
  \centering
  \setlength{\tabcolsep}{4pt}
  \begin{tabular}{@{}lrr@{}}
    \toprule
    Experiment & Fastest quartile & Slowest quartile \\
    \midrule
    Origami mirror        & $8/4{,}841$ ($0.2\%$) & $810/4{,}841$ ($16.7\%$) \\
    Clifford-proxy mirror & $2/238$ ($0.8\%$)     & $52/238$ ($21.8\%$) \\
    Non-Clifford mirror   & $5/217$ ($2.3\%$)     & $74/217$ ($34.1\%$) \\
    Toffoli               & $77/264$ ($29.2\%$)   & $152/264$ ($57.6\%$) \\
    Weight-8 $ZZ$         & $0/227$ ($0.0\%$)     & $57/227$ ($25.1\%$) \\
    Weight-8 $XX$         & $1/228$ ($0.4\%$)     & $84/228$ ($36.8\%$) \\
    \bottomrule
  \end{tabular}
  \caption{Failures among accepted shots in the fastest and slowest
  timing quartiles. Each entry gives the failure count, shot count, and
  failure rate. The weight-8 rows show the non-Clifford rotation, where
  failure means at least one failed same-basis check. The other rows
  report logical block failures.}
  \label{tab:decoder-timing-outcomes}
\end{table}

\section{Pauli-steering compilation and optimization}
\label{app:steering}

We give a more detailed account of our Pauli steering approach to compilation. Recall that we have a set of elementary Clifford gates $\mathcal{C} = \{\sigma_{a,b,c,H,S}, S_i\}$ that generate a group $\mathcal{G}$. We will give a direct proof that $\mathcal{G}$ consists of all 8-qubit Cliffords. We can inject the non-Clifford $T_i$ gate to complete a universal gate set. For concreteness, we will choose logical qubit $i=4$ as the target for state injection, observing that $S_i$ and $T_i$ for $i=0,1,2,3,4$ can be related to $S_4$ and $T_4$, respectively, using the automorphism gates $\sigma_a,\sigma_b,\sigma_c$ which are free to implement.

Now, consider a general Clifford + $T$ circuit. This consists of a unitary component followed by final measurements of all qubits in the Pauli basis. Using commutation rules, all Clifford gates can be moved to the end~\cite{Litinski_2019}, transforming the non-Clifford rotations in between, and also transforming the final Pauli measurements. The unitary component of the resulting circuit now consists entirely of non-Clifford rotations and takes the following form,
\begin{equation} \label{eq:ppr}
    \begin{aligned}
        U =R_{P_m}\left(\frac{\pi}{8}\right) \dots R_{P_2}\left(\frac{\pi}{8}\right) R_{P_1}
        \left(\frac{\pi}{8}\right) 
    \end{aligned}
\end{equation}
where $m$ is the number of $T$ gates. We use
$R_P(\theta)=e^{+i\theta P}$. Up to global phase, the conventional gates
are $T_i=R_{-Z_i}(\pi/8)$ and $S_i=R_{-Z_i}(\pi/4)$. In general, Eq.~\eqref{eq:ppr} is only true up to a residual Clifford unitary at the end of the circuit, but this Clifford can often be dealt with by modifying the final measurement basis \cite{Litinski_2019}, and it does not appear in the circuits we consider, so we omit it here. The Pauli steering approach to compilation involves finding a sequence of Clifford circuits $C_1,\dots,C_m$ built from our Clifford gate set $\mathcal{C}$ such that $-P_i = (C_i \dots C_1)^\dagger Z_4 (C_i \dots C_1)$. Thus
$R_{P_i}(\pi/8) \propto (C_i \dots C_1)^\dagger T_4 (C_i \dots C_1)$,
and Eq.~\eqref{eq:ppr} becomes, up to a global phase,
\begin{equation}
    U =C_1^\dagger \dots C_m^\dagger T C_{m} \dots T C_{2} T C_{1}
\end{equation}
where $T\equiv T_4$ is our injected non-Clifford gate.
We aim to find a steering circuit that minimizes the cost function  $c = n_{\sigma_S} + n_S$ where $n_{\sigma_S}$ and  $n_S$ are the number of $\sigma_S$ gates and $S_4$ gates, in the compiled circuit, respectively.
We first explore the orbit of $\overline{Z}_4$, the logical operator targeted by state teleportation, under the Cliffords gates contained in $\mathcal{C}$. We perform a breadth-first search that finds a sequence of gates that maps $\overline{Z}_4$ to a given Pauli in the orbit using the minimal number of $\sigma_S$ and $S_4$ gates. More precisely, we define the group of free Cliffords $\mathcal{G}_F = \langle \sigma_a,\sigma_b,\sigma_c,\sigma_H\rangle\subset \mathcal{G}$, the corresponding orbit $\mathcal{O}^{(0)} = \{g Z_4 g^\dagger : g\in \mathcal{G}_F\}$, and then recursively define sets of Pauli operators,
\begin{equation}
    \mathcal{O}^{(r)} = \{gs \mathcal{O}^{(r-1)} s^\dagger g^\dagger : g\in \mathcal{G}_F, s\in \{\sigma_S,S_4\}\}
\end{equation}
After some layer $r_{\mathrm{max}}$, no new Paulis appear and we can end the procedure. The union of all of these sets $\mathcal{O} = \bigcup_{r=0}^{r_{\mathrm{max}}} \mathcal{O}^{(r)}$ is the full orbit of $Z_4$ under $\mathcal{C}$.
Given a Pauli $P\in\mathcal{O}$, we can define the cost $c(P)$ to be the smallest value $r$ such that $P\in\mathcal{O}^{(r)}$. 

We find that $\mathcal{O}$ contains all 65535 non-trivial Pauli operators on 8 logical qubits after $r_{\mathrm{max}} = 6$ layers. The orbit counts Pauli axes up to sign. Conjugating the injected
$S_4$ gives, up to global phase, a rotation $R_P(\pm\pi/4)$ about each
axis. These rotations generate all Cliffords, so $\mathcal{G}$ contains
all 8-qubit Cliffords. The maximum cost $c(P)$ across all Paulis is 6 while the mean is $\sim 3.9$.
Note that, due to the non-local nature of the generating Cliffords, there is little correlation between the weight of $P$ and its cost $c(P)$. For example, Pauli operators that act non-trivially on all 8 logical qubits appear already at layer $r=2$. 

During the process of building the set $\mathcal{O}$, we record the sequence of Clifford gates that was applied to reach each Pauli. This results in a lookup table containing the minimal cost gate sequence to steer $Z_4$ to $P$ for any $P$. When we want to implement a sequence of many Pauli rotations $R_{P_1}(\theta),\dots,R_{P_m}(\theta)$, we could simply use this table to synthesize each rotation individually, which would give total cost $\bar{c} = \sum_{i=1}^m c(P_i)$. However, we can do better by steering towards all target Paulis simultaneously. Consider the target set of Paulis $\mathcal{P} = \{ P_1,\dots, P_m\}$ which has total cost $\bar{c}$. Conjugating with a Clifford operator $g\in \mathcal{G}$ modifies this set to $g\mathcal{P}g^\dagger$ which has total cost $\bar{c}' = \sum_{i=1}^m c(gP_i g^\dagger)$. If the new cost satisfies $\bar{c}' - \bar{c} + c(g) < 0$, where $c(g)$ is the number of $\sigma_S$ and $S_4$ gates in $g$, then conjugating by $g$ reduces the overall cost of implementing the target Pauli rotations. Ideally, we would select the $g\in \mathcal{G}$ which minimizes $\bar{c}' - \bar{c} + c(g)$. However, since the full Clifford group is too large, we instead consider only those Clifford gates with $c(g) \leq 2$. If we ever reach a point where no such $g$ can reduce the total cost, we choose the lowest-cost Pauli from the list and synthesize it according to the lookup table\footnote{This is assuming the list of Paulis is unordered, or that all Paulis in the list commute. If instead the Pauli rotations must be applied in a certain order, we synthesize the next Pauli in this ordering.}. Eventually, every Pauli in the list will be synthesized, and the procedure ends. 

\paragraph{Weight-8 rotation sequence.}
The conventional logical gate is
$T_4=e^{i\pi/8}\exp[-i(\pi/8)\bar Z_4]$.
Using $C^\dagger\bar Z_4 C=-\bar P$ and accounting for the conditional
$S_4$ correction and Pauli byproducts, the ideal sequence gives
\begin{equation}
\begin{aligned}
 C^\dagger T_4 C &\approx
 \exp\!\left[-i\tfrac{\pi}{8}\,C^\dagger\bar Z_4 C\right]\\
 &=\exp\!\left[+i\tfrac{\pi}{8}\,\bar P\right]=U ,
\end{aligned}
\label{eq:wt8-conjugation}
\end{equation}
where $U$ is defined in Eq.~\eqref{eq:target_rotation} and $\approx$ denotes
equality up to a global phase.

Write $a,b,c,h,s$ for the native gates
$\sigma_a,\sigma_b,\sigma_c,\sigma_H,\sigma_S$, respectively.
The steering gates below are listed in execution order from left to right.
\begin{equation}
\begin{aligned}
C:\quad &\mathtt{cbcabcab}\,s^\dagger h\,\mathtt{abcabcb}\,s^\dagger h\,\mathtt{cabcba},\\
C^\dagger:\quad &\mathtt{abcbac}\,(hs)\,\mathtt{bcbacba}\,(hs)\,\mathtt{bacbacbc}.
\end{aligned}
\label{eq:wt8-gate-sequence}
\end{equation}
After an initial full Bring's code syndrome-extraction round, we apply $C$, teleport $T_4$,
and teleport an $S_4$ correction if the decoded merge bit is one. We
then apply $C^\dagger$ and measure in the chosen readout basis. The
Clifford proxy uses an $S_4$ teleportation and a conditional $Z_4$
teleportation. Each teleportation uses three reduced merge rounds and
one full round after splitting the blocks (Sec.~\ref{sec:surgery}).
During steering, a full round follows each $s^\dagger$ and each $h$ in
$C$, and each parenthesized $hs$ pair in $C^\dagger$. The $a,b,c$
gates are virtual relabelings. The steering gate $h$ is separate from
the physical Hadamards used for basis preparation or readout.

\paragraph{Circuit-level CNOT counts.}
A full Bring's syndrome-extraction round uses 110 CNOTs. Each reduced merge round
uses 45 CNOTs, including six for the Steane flags. Preparing the encoded $T$
resource uses 20 CNOTs, and preparing a Clifford resource uses 11, including its
parity check. A circuit with $N_{\mathrm{full}}$ full rounds, $N_{\mathrm{merge}}$
reduced merge rounds, $N_T$ $T$ resources, and $N_{\mathrm{Cliff}}$ Clifford
resources therefore uses
\begin{equation}
  N_{\mathrm{CNOT}} = 110\,N_{\mathrm{full}} + 45\,N_{\mathrm{merge}}
  + 20\,N_T + 11\,N_{\mathrm{Cliff}}.
  \label{eq:cnot-count}
\end{equation}
For the weight-8 non-Clifford circuit with $k\in\{0,1\}$ conditional corrections,
$N_{\mathrm{full}}=8+k$, $N_{\mathrm{merge}}=3+3k$, $N_T=1$, and
$N_{\mathrm{Cliff}}=k$, giving $1{,}035+256k$ CNOTs. The Clifford proxy replaces
the $T$ resource with a Clifford resource and uses 9 fewer.

\subsection{Toffoli Experiment Compilation Details}
\label{sec:toffoli_deets}

For a path with $k$ conditional corrections ($0\leq k\leq 7$), the
circuit uses $37+k$ full Bring's syndrome-extraction rounds and $27+3k$
reduced merge rounds, for $64+4k$ rounds in total. The full rounds comprise
one initial preparation
round, 27 rounds during steering, and $9+k$ rounds after splitting the
blocks. Each teleportation uses three reduced merge rounds.
A full round measures all 22 code stabilizers, while a
merged round measures nine checks on the coupled data and
resource blocks. The offline final decoder retains the
accumulated history across the circuit. Depending on the path,
its decoding problem contains 1,156--1,576 detectors and
32,515--42,252 modeled fault variables.

The seven non-Clifford rotations act about the commuting signed logical Pauli axes
\begin{equation}
\begin{split}
\mathcal{P}_{\mathrm{Toff}}=\{&-\bar{Z}_0,-\bar{Z}_1,-\bar{X}_2,
\bar{Z}_0\bar{Z}_1,\bar{Z}_0\bar{X}_2,\\
&\bar{Z}_1\bar{X}_2,-\bar{Z}_0\bar{Z}_1\bar{X}_2\},
\end{split}
\label{eq:ccx-pauli-axes}
\end{equation}
and their $\pi/8$ rotations compose to the Toffoli gate up to a global phase,
$\mathrm{Toff}_{012}\propto\prod_{P\in\mathcal{P}_{\mathrm{Toff}}}R_P(\pi/8)$.
Seven $T$ gates are optimal for unitary, ancilla-free synthesis of a
Toffoli gate when Clifford gates are treated as free
\cite{gosset2013algorithmtcount}. We use this construction because it acts
directly on the three logical qubits already present in the block and
provides a test of repeated state teleportation and real-time feed-forward.
With an additional logical ancilla and measurement-assisted synthesis, the
$T$ count can instead be reduced to four~\cite{jones2013toffoli}; this is a
different space--time tradeoff from the one tested here. 

In addition to the 7 $T$-teleportations, our Toffoli implementation uses two $S$-teleportations as part of the steering circuit. Because each of
the seven $T$ teleportations may require a conditional $S$ correction, the
implemented circuit can use as many as 16 state teleportations in total.

All state teleportations are addressed to $\bar{L}_4$ because $\bar{L}_4$ is
the fixed teleportation port of the reduced-adapter protocol; it is not the
target qubit of the Toffoli gate. 
We then perform the local teleportation and update the remaining axes in the new Clifford frame. In
this way, teleportations through the single port act on logical qubits $0$,
$1$, and $2$, including on their multi-qubit products. Directly injecting
on those three logical qubits would require additional addressable
teleportation layouts and would not reduce the seven non-Clifford rotations in
this synthesis, nor would it reduce the steering cost $n_{\sigma_S}+n_S$.

\paragraph{Toffoli gate sequence.}
The sequence uses the native gate symbols $a,b,c,h,s$ of
Eq.~\eqref{eq:wt8-gate-sequence}. The circuit runs the sequence from left to
right and top to bottom, between the initial full Bring's round and the
final data measurement. Each $T_4$ marks a $T$-resource teleportation with a conditional
$S_4$ correction selected by the decoded merge bit. The $S_4^\dagger$ and
$S_4$ entries mark the two fixed Clifford teleportations.
\begin{equation}
\begin{aligned}
 &\mathtt{cbcabcaba}\,T_4\\
 &\mathtt{abacbacbccbabcaba}\,T_4\\
 &\mathtt{abacbabc}\,h\,\mathtt{babcbca}\,T_4\\
 &\mathtt{acbcbab}\,h\,h\,\mathtt{cbabc}\,s^\dagger\,\mathtt{babcbcba}\,
   s^\dagger\,h\,\mathtt{abc}\,S_4^\dagger\\
 &h\,\mathtt{abcbcaba}\,T_4\\
 &\mathtt{abacbcba}\,h\,h\,\mathtt{ababcaba}\,s^\dagger\,h\,\mathtt{abcba}\,T_4\\
 &\mathtt{abcba}\,(hs)\,\mathtt{abacbaba}\,h\,\mathtt{a}\,s^\dagger\,h\,\mathtt{bcabcba}\,T_4\\
 &\mathtt{abcbacb}\,h\,h\,\mathtt{bcababca}\,s^\dagger\,h\,\mathtt{bcbcabca}\\
 &\quad s^\dagger\,h\,\mathtt{bcbcabca}\,T_4\\
 &\mathtt{acbacbcb}\,(hs)\,\mathtt{acbacbcb}\,(hs)\,\mathtt{acbabacb}\,(hs)\,\mathtt{a}\,S_4\\
 &\mathtt{cba}\,(hs)\,\mathtt{abcbcbab}\,s\,\mathtt{cbabc}\,h .
\end{aligned}
\label{eq:toffoli-gate-sequence}
\end{equation}
A full syndrome round follows each standalone $h$, $s$, or $s^\dagger$
and each parenthesized $hs$ pair. The 12 fold-transversal phase gates
and two fixed Clifford teleportations give the steering cost of 14.

Using the CNOT costs of Appendix~\ref{app:steering} [Eq.~\eqref{eq:cnot-count}]
with $N_{\mathrm{full}}=37+k$, $N_{\mathrm{merge}}=27+3k$, $N_T=7$, and
$N_{\mathrm{Cliff}}=2+k$, the circuit uses $N_{\mathrm{CNOT}}=5{,}447+256k$ CNOTs.
The circuit also uses 144 CZ gates in the folds, plus seven controlled-$H$
gates and one $R_{ZZ}(\pi/4)$ gate per $T$ resource. The full circuit
compiles to $5{,}647+256k$ native $R_{ZZ}$ gates on Helios. Decomposing
these gates using one CNOT per $R_{ZZ}(\pi/2)$ and two per
$R_{ZZ}(\pi/4)$ gives $5{,}654+256k$ CNOTs.

\begin{figure*}[p]
\centering
\includegraphics[width=\textwidth,height=0.87\textheight,keepaspectratio]{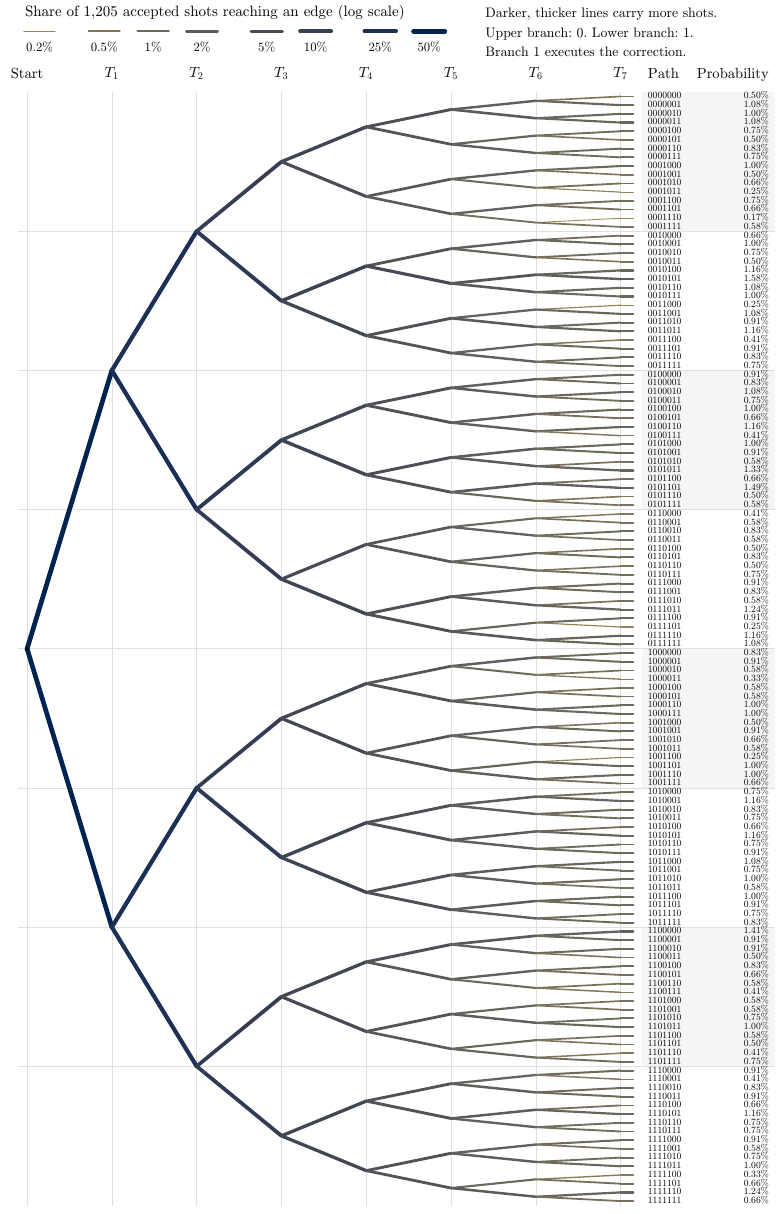}
\caption{Executed Toffoli paths for the 1,205 accepted shots. Edge colors
show the fraction of accepted shots reaching each edge on a logarithmic
scale. Each leaf gives the observed probability of the complete
seven-bit path in injection order.}
\label{fig:toffoli-branch-tree}
\end{figure*}

Figure~\ref{fig:toffoli-branch-tree} shows the observed distribution of
executed paths. In the ideal circuit, each injection splits equally
between its two branches for any earlier path, giving probability
$2^{-7}$ for each complete path.

\begin{table}[htb]
\centering
\footnotesize
\setlength{\tabcolsep}{4pt}
\begin{tabular}{@{}llrrr@{}}
\toprule
Circuit & Setting & Accepted & \multicolumn{2}{c}{Correction, count (\%)} \\
\cmidrule(lr){4-5}
 & & & Skipped & Executed \\
\midrule
C & $ZZ$ & 960 & 489 (50.94) & 471 (49.06) \\
C & $XX$ & 975 & 492 (50.46) & 483 (49.54) \\
C & $ZX$ & 961 & 480 (49.95) & 481 (50.05) \\
C & $XZ$ & 961 & 504 (52.45) & 457 (47.55) \\
C & All & 3,857 & 1,965 (50.95) & 1,892 (49.05) \\
\midrule
NC & $ZZ$ & 927 & 470 (50.70) & 457 (49.30) \\
NC & $XX$ & 927 & 453 (48.87) & 474 (51.13) \\
NC & $ZX$ & 943 & 471 (49.95) & 472 (50.05) \\
NC & $XZ$ & 939 & 457 (48.67) & 482 (51.33) \\
NC & All & 3,736 & 1,851 (49.55) & 1,885 (50.45) \\
\bottomrule
\end{tabular}
\caption{Branch taken by the conditional correction in the weight-8
experiment, among accepted shots. Settings are labeled by preparation then
readout basis. C denotes the Clifford proxy and NC the non-Clifford
circuit. Percentages are of the accepted shots in each row; the ideal
value is 50\%.}
\label{tab:wt8-branches}
\end{table}

\section{Leakage and postselection}
\label{app:leakage}

Every data qubit is read out in a leakage-resolving ternary basis. A shot is
discarded if any of the 30 data qubits reports leakage at final readout or,
in the non-Clifford circuits, if an encoded-$T$ preparation flag fires.
Circuits without encoded-$T$ resources use only the leakage criterion. All
reported scores are conditional on passing the applicable checks, and raw and
corrected comparisons use the same accepted shots. Table~\ref{tab:acceptance}
gives the counts for each experiment, including shots that fail both checks.
All four experiments used leakage repumping~\cite{hayes2020leakage,lavasani2026quantum}.

\begin{table}[htb]
\centering
\footnotesize
\setlength{\tabcolsep}{2.5pt}
\begin{tabular}{lrrrrr}
\toprule
Experiment & Shots & Leak. & $T$ flags & Both & Accepted (\%) \\
\midrule
Origami & 20,000 & 584 & -- & -- & 19,416 (97.08) \\
$T$--$T^\dagger$ (C) & 1,000 & 34 & -- & -- & 966 (96.60) \\
$T$--$T^\dagger$ (NC) & 1,000 & 34 & 82 & 2 & 886 (88.60) \\
Weight-8 (C) & 4,000 & 143 & -- & -- & 3,857 (96.43) \\
Weight-8 (NC) & 4,000 & 118 & 148 & 2 & 3,736 (93.40) \\
Toffoli & 1,600 & 104 & 319 & 28 & 1,205 (75.31) \\
\bottomrule
\end{tabular}
\caption{Shot acceptance for the reported experiments. C denotes the
Clifford proxy and NC the non-Clifford circuit. Leakage and flag counts
are each taken over all shots in the row; ``Both'' is their intersection,
so $N_{\mathrm{acc}}=N-N_{\mathrm{leak}}-N_{\mathrm{flag}}+N_{\mathrm{both}}$..}
\label{tab:acceptance}
\end{table}

\clearpage

\bibliography{bibliography}

\end{document}